\documentclass[aps,physrev,reprint,longbibliography,superscriptaddress,amsmath,amssymb,floatfix]{revtex4-2}
\usepackage[T1]{fontenc}
\usepackage[utf8]{inputenc}
\usepackage{graphicx}
\usepackage{bm}
\usepackage{booktabs}
\usepackage{xcolor}
\usepackage[colorlinks=true,linkcolor=blue,citecolor=blue,urlcolor=blue]{hyperref}
\graphicspath{{figures/}}
 
\usepackage{placeins}
\newif\ifdraftnotes
\draftnotesfalse

\makeatletter
\newenvironment{appendixtable}{\par\addvspace{12pt}\noindent\begin{minipage}{\textwidth}\def\@captype{table}}{\end{minipage}\par\addvspace{12pt}}
\makeatother
\newcommand{\Tr}{\operatorname{Tr}}
\newcommand{\ket}[1]{\lvert #1\rangle}
\newcommand{\bra}[1]{\langle #1\rvert}
 
\begin{document}
\title{Quantum Reservoir Computing as a Denoiser for Diffusion-Based \\ Quantum-State Reconstruction and Image Generation}
\author{Giovanni S. Franco}
\email{gs.franco@unesp.br}
\affiliation{School of Sciences, S\~ao Paulo State University (UNESP),
Bauru, SP 17033-360, Brazil}
 
\author{Felipe Mahlow}
\affiliation{School of Sciences, S\~ao Paulo State University (UNESP),
Bauru, SP 17033-360, Brazil}
 
\author{Rafael Sim\~oes do Carmo}
\affiliation{School of Sciences, S\~ao Paulo State University (UNESP),
Bauru, SP 17033-360, Brazil}
 
\author{Pedro M. Prado}
\affiliation{Department of Computing, Federal University of S\~ao Carlos (UFSCar),
S\~ao Carlos, SP, Brazil}
 
\author{Renato Dias de Souza}
\affiliation{School of Sciences, S\~ao Paulo State University (UNESP),
Bauru, SP 17033-360, Brazil}
 
\author{Felipe Fernandes Fanchini}
\affiliation{School of Sciences, S\~ao Paulo State University (UNESP),
Bauru, SP 17033-360, Brazil}
\affiliation{Hospital Israelita Albert Einstein,
S\~ao Paulo, SP 05652-900, Brazil}
 
\begin{abstract}
Diffusion models have emerged as an alternative for generating quantum-state ensembles and synthetic images. They rely on progressively corrupting the data and training a neural-network denoiser to guide the reverse process. We propose a denoiser based on quantum reservoir computing, in which a fixed reservoir extracts features from the noisy input and the diffusion time step, and a trained classical ridge readout estimates the clean representation. To assess this approach, we consider annealing-based reservoirs, using simulated quantum annealing and a D-Wave quantum processor, and simulated digital reservoirs. The benchmarks cover direct reconstruction of pure and thermal mixed quantum states from corrupted Pauli representations and iterative latent-space generation of Fashion-MNIST and BloodMNIST images. The results demonstrate the feasibility of quantum reservoir computing as a denoiser for quantum-state reconstruction and image generation, with training confined to a classical linear readout. A simulated digital reservoir with multi-basis encoding and a full Pauli readout improves on the classical ridge baseline in every benchmark. Experiments on a D-Wave processor further show that both tasks can be performed on current quantum annealing hardware, with hardware-derived features improving the mean reconstruction fidelity over the classical baseline for most quantum-state families.
\end{abstract}
\maketitle

\section{Introduction}
\label{sec:introduction}

Synthetic data generation has become an important area of machine learning. It makes it possible to study controlled families of examples and to supplement datasets when collecting new samples is costly. In quantum information, it can be used to generate ensembles of pure and mixed states, which provide controlled benchmarks for assessing how reconstruction depends on the target state and the level of corruption~\cite{chen2024qgdm,zhang2023quddpm}. In computer vision, synthetic images can augment available datasets and help assess whether a generative model captures the structure and variability of real images.

Diffusion models are a prominent class of methods for synthetic data generation~\cite{sohldickstein2015diffusion,ho2020ddpm}. A forward process progressively corrupts the data with noise, and a trained denoiser learns to reverse this corruption, generating new samples from noise. In latent diffusion, the same procedure is applied to a compressed representation of the data, as is common in image synthesis~\cite{rombach2022latent}. Quantum diffusion models naturally extend this methodology to quantum data, implementing the forward and reverse processes on quantum states~\cite{chen2024qgdm,zhang2023quddpm}. Quantum models have also been used within the classical framework, for instance as variational circuits trained to denoise image latents~\cite{defalco2024quantumlatent}. In these approaches, the quantum component is typically a parameterized circuit whose parameters must be optimized, which can be costly on current quantum hardware~\cite{mcclean2018barren}.

Here we present a diffusion model whose time-conditioned denoiser uses quantum reservoir computing (QRC)~\cite{fujii2017reservoir,innocenti2023potential}. In QRC, the dynamics of a fixed quantum system maps the input onto a set of measured observables, and only a classical readout is trained, so the quantum component requires no optimization. In our denoiser, the reservoir receives the noisy representation and the diffusion time step, and a ridge readout uses the resulting features to estimate the clean representation. We implement the reservoir in two ways. Annealing-based reservoirs, motivated by previous work that used quantum annealers to extract features for classification~\cite{sakurai2026annealer}, are run with simulated quantum annealing and on a D-Wave quantum processing unit~\cite{dwave2026annealing,dwave2026parameters}. Digital reservoirs are simulated quantum circuits read out through ZZ or full-Pauli (up to two-body) observables.

We apply the same denoiser architecture to two tasks. For quantum states, it directly reconstructs pure and thermal mixed states from corrupted Pauli-vector representations. For images, it iteratively generates synthetic Fashion-MNIST and BloodMNIST samples in the ten-dimensional latent space of a frozen autoencoder~\cite{xiao2017fashion,yang2023medmnist}. We compare each reservoir implementation with a classical ridge readout applied directly to the noisy input and diffusion time. In addition, a digital comparison at matched observable counts probes the role of which observables are measured, and a multilayer perceptron provides a nonlinear classical control.

We find that features from all reservoir implementations, including the D-Wave processor, can be incorporated into both reconstruction and generation. In the main five-model comparison, the digital full-Pauli readout gives the highest mean reconstruction fidelities and the lowest mean image distances. The effect of the annealing features varies with the target family in state reconstruction, and these features do not improve image quality over classical ridge. The controls show that the benefit of reservoir features depends on the task, the measured observables, and the classical reference. At matched observable counts, a restricted set of Pauli observables improves on ZZ for some benchmarks but not uniformly, and the MLP remains competitive.


To present these results, the paper is organized as follows. Section~\ref{sec:diffusiontheory} introduces the forward process and quantum reservoir denoiser. Sections~\ref{sec:reservoirimplementations} and~\ref{sec:benchmarks} describe the reservoir implementations and the evaluation protocol. Section~\ref{sec:results} reports the reconstruction, generation, and control comparisons. Sections~\ref{sec:discussion} and~\ref{sec:conclusion} discuss and summarize the findings.
 
\section{Diffusion model with quantum-reservoir denoising}
\label{sec:theory}

In this section, we present the construction of the diffusion model whose denoiser is based on a quantum reservoir. We begin with the general framework, in which we define the forward process for the quantum-state and image tasks and introduce the fundamental concepts of QRC. We then show how the reservoir features are combined with a trained classical readout to estimate the clean representation, and how this estimate is used in each task. Next, we describe the analog and digital implementations of the reservoir, based on quantum annealing and on fixed quantum circuits, respectively. Finally, we present the quantum-state and image benchmarks, the evaluation protocol and metrics, and the classical baselines and controlled comparisons.

\subsection{General framework}
\label{sec:diffusiontheory}

A diffusion model pairs a forward process that progressively corrupts data with a learned denoiser that recovers structure from the corrupted inputs~\cite{sohldickstein2015diffusion,ho2020ddpm}. We write $\bm x_0$ for a clean sample and $\bm x_t$ for its representation at diffusion step $t$. For the quantum-state task, $\bm x_t=\bm r_t$ is a vector of Pauli expectation values (Sec.~\ref{sec:quantumstates}). For the image task, $\bm x_t$ is a latent vector in the space of a frozen autoencoder. Both tasks train a classical readout to estimate $\bm x_0$ from the noisy input, the diffusion time, and features supplied by a fixed quantum reservoir.

\subsubsection{Forward process and time conditioning}

The diffusion step $t$ sets the corruption level through the schedule $\{\beta_t\}_{t=1}^{T}$, with $\alpha_t=1-\beta_t$ and $\bar\alpha_t=\prod_{\tau=1}^{t}\alpha_\tau$.

We use $T=50$ diffusion steps and the cosine schedule~\cite{nichol2021improved}
\begin{align}
 f(t)&=\cos^2\!\left[\frac{t/T+0.008}{1.008}\frac{\pi}{2}\right],\nonumber\\
 \beta_t&=\operatorname{clip}\!\left(1-\frac{f(t)}{f(t-1)},10^{-8},0.999\right),\nonumber\\
 \bar\alpha_t&=\prod_{\tau=1}^{t}(1-\beta_\tau).
 \label{eq:methodschedule}
\end{align}

\emph{Quantum states.} For quantum-state reconstruction, corruption is applied to the density operator so that the input remains a physical state. At each sampled time, the clean target $\rho_0$ is mixed with an independently drawn random density operator $\sigma$:
\begin{equation}
 \rho_t=\bar\alpha_t\rho_0+(1-\bar\alpha_t)\sigma.
 \label{eq:stateforward}
\end{equation}
We draw $\sigma=GG^\dagger/\Tr(GG^\dagger)$ from the Hilbert--Schmidt ensemble, where $G$ is a $d\times d$ complex Gaussian matrix and $d$ is the Hilbert-space dimension~\cite{zyczkowski2001induced}. In the Pauli representation of Eq.~\eqref{eq:pauli}, the same mixture is
\begin{equation}
 \bm r_t=\bar\alpha_t\bm r_0+(1-\bar\alpha_t)\bm s,
 \label{eq:forward}
\end{equation}
where $\bm s$ is the Pauli vector of $\sigma$. Even a pure target can yield a mixed input. The quantum-state training pairs are balanced across the diffusion time points.

\emph{Image latents.} The Gaussian forward process corrupts the clean latent $\bm x_0$ according to the same schedule. A noisy latent at step $t$ can be sampled directly~\cite{ho2020ddpm}:
\begin{equation}
 \bm x_t=\sqrt{\bar\alpha_t}\,\bm x_0
          +\sqrt{1-\bar\alpha_t}\,\bm\epsilon,
 \qquad \bm\epsilon\sim\mathcal N(0,I).
 \label{eq:classicalforward}
\end{equation}
As $\bar\alpha_t$ decreases, the signal contribution weakens and the noise contribution grows. With sufficiently small $\bar\alpha_T$, this gives the approximate standard Gaussian reference distribution used to start reverse sampling in the image latent space. The closed form allows training pairs at any step to be drawn directly.

\emph{Time conditioning.} At each denoising evaluation, the reservoir receives the current sample and two sinusoidal time channels,
\begin{equation}
 \bm u_t=[\bm x_t,\sin(2\pi t/T),\cos(2\pi t/T)].
 \label{eq:reservoirinput}
\end{equation}
The two channels encode the $T$ time points as distinct phases and keep the time-dependent inputs bounded for the annealing fields and the digital state encoding. The readout also receives a separate ten-component sinusoidal embedding $\bm e(t)$.

\subsubsection{Quantum-reservoir-based denoising}
\label{sec:qrcdenoising}

\begin{figure*}[t]
 \centering
 \includegraphics[width=\textwidth]{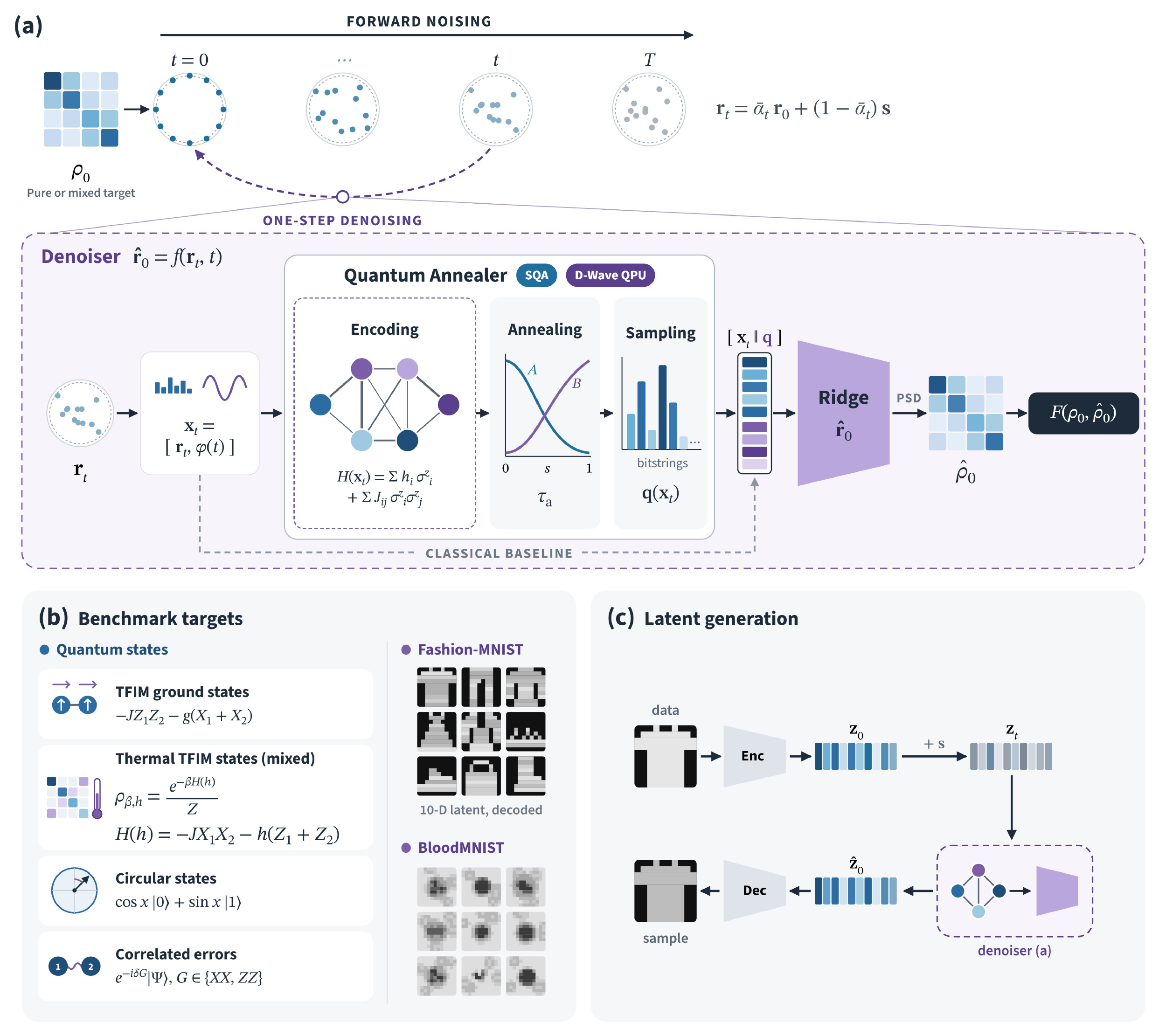}
 \caption{Overall reservoir-assisted diffusion architecture. The noisy representation and diffusion time determine the reservoir input. Fixed quantum processing supplies additional features to a trained classical readout, which estimates the clean representation. For quantum-state reconstruction, the prediction is converted into a physical density operator before fidelity evaluation. The image-generation application operates in the latent space of an autoencoder.}
 \label{fig:architecture}
\end{figure*}

During reverse sampling, a denoiser evaluated at the current noise level guides the update toward a less noisy sample~\cite{song2021ddim,song2021sde,karras2022design}. Our denoiser supplies this information by predicting the clean representation $\widehat{\bm x}_0$. A quantum reservoir contributes features to that prediction, as shown in Fig.~\ref{fig:architecture}.

In QRC, a fixed quantum transformation converts each input into measurable features~\cite{fujii2017reservoir,innocenti2023potential}. For observable $O_k$, this can be written as
\begin{equation}
 \phi_k(\bm u_t)=\Tr\!\left[O_k\,\mathcal E_{\theta,\bm u_t}
                    (\rho_{\mathrm{init}})\right],
 \label{eq:reservoirfeatures}
\end{equation}
where $\rho_{\mathrm{init}}$ is the initial reservoir state and $\mathcal E_{\theta,\bm u_t}$ represents the input-dependent encoding and evolution at fixed reservoir parameters $\theta$. Each denoising call extracts features from its own input $\bm u_t$. Section~\ref{sec:reservoirimplementations} specifies the analog and digital implementations of this transformation.

For implementation $m$, we concatenate the noisy input, the time embedding, and the reservoir features:
\begin{equation}
 \bm z_m=[\bm x_t,\bm e(t),\bm\phi_m(\bm u_t)].
 \label{eq:combinedfeatures}
\end{equation}
The trainable classical readout uses $\bm z_m$ to predict the clean representation $\widehat{\bm x}_0$.

\subsubsection{Readout training and use of the denoiser}
\label{sec:readouttraining}

Each reservoir implementation has its own classical readout. After standardization using training-set statistics, the readout predicts
\begin{equation}
 \widehat{\bm x}_0=W_m\widetilde{\bm z}_m+\bm b_m,
 \label{eq:readout}
\end{equation}
by minimizing the ridge objective~\cite{hoerl1970ridge}
\begin{equation}
 \sum_n\|W_m\widetilde{\bm z}_{m,n}+\bm b_m-\bm x_{0,n}\|_2^2
 +\lambda\|W_m\|_F^2.
 \label{eq:ridge}
\end{equation}
Training fits $W_m$ and $\bm b_m$, and validation error selects $\lambda$. The reservoir parameters are held fixed.

For quantum-state reconstruction, the noisy Pauli coordinates enter the reservoir as classical data. One denoising evaluation yields $\widehat{\bm r}_0$, which is converted into a matrix using Eq.~\eqref{eq:pauli}. We project its eigenvalues onto the probability simplex to obtain the positive-semidefinite, unit-trace estimate $\widehat\rho_0$~\cite{smolin2012physical}. The same projection applies to pure and mixed targets.

For image generation, reverse sampling starts from Gaussian noise in latent space. Each step uses the current latent and time to compute a new clean estimate with Eq.~\eqref{eq:readout}. That estimate guides the update to the next latent along the reverse trajectory. The frozen decoder maps the final latent into image space. Section~\ref{sec:benchmarks} gives the evaluation protocols for both tasks.

\subsection{Analog and digital reservoir implementations}
\label{sec:reservoirimplementations}

\begin{figure*}[t]
 \centering
 \includegraphics[width=\textwidth,height=0.66\textheight,keepaspectratio]{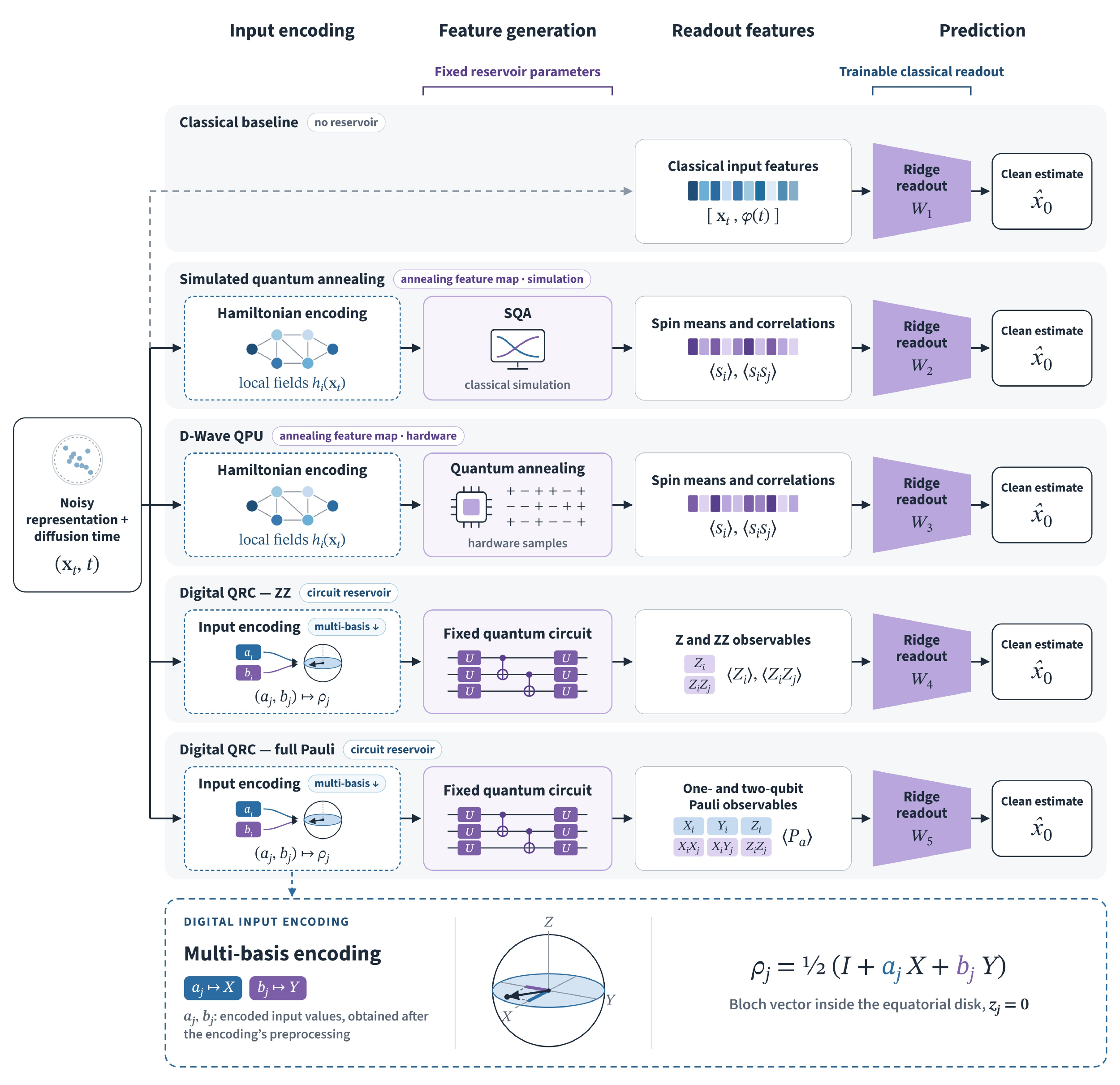}
 \caption{Implementations of the denoising architecture. The classical baseline uses the noisy input and its time embedding. SQA and the D-Wave QPU encode the input into local Ising fields and extract spin means and pair correlations from sampled configurations. The digital implementations use multi-basis encoding, followed by a fixed quantum circuit and either a ZZ readout (observables $Z_i$ and $Z_iZ_j$) or the complete set of one- and two-qubit Pauli observables. The inset illustrates the digital input state, whose Bloch vector lies in the equatorial disk. Each implementation has its own trained ridge readout. In all reservoir variants, the measured features are concatenated with the classical input features before regression; these additional connections are omitted from the schematic. The local fields depend on both $\bm x_t$ and $t$, as made explicit in the text.}
 \label{fig:implementations}
\end{figure*}

The reservoir in Sec.~\ref{sec:diffusiontheory} can extract features through quantum annealing or through a fixed gate-based circuit (Fig.~\ref{fig:implementations}). Both implementations supply the feature vector in Eq.~\eqref{eq:combinedfeatures}. The analog strategy includes simulated quantum annealing (SQA) and execution on a D-Wave quantum processing unit (QPU). The digital circuits are evaluated in simulation.

\subsubsection{Analog implementation}

For SQA and the QPU, the input $\bm u_t$ is mapped to bounded local fields $h_i(\bm u_t)$ using channel-wise centering and scaling fitted on the training set. Random couplings $J_{ij}$ are drawn once per reservoir realization and held fixed. The resulting annealing Hamiltonian is~\cite{dwave2026annealing}
\begin{align}
 H_{\mathrm{res}}(s;\bm u_t)
 ={}&-\frac{A(s)}{2}\sum_i X_i\nonumber\\
 &+\frac{B(s)}{2}\left[\sum_i h_i(\bm u_t)Z_i
 +\sum_{i<j}J_{ij}Z_iZ_j\right],
 \label{eq:annealhamiltonian}
\end{align}
Along the annealing coordinate $s$, the schedule functions $A(s)$ and $B(s)$ control the relative weights of the transverse driver and the Ising term. Diffusion time $t$ enters through $\bm u_t$. The couplings and annealing durations are fixed during readout training.
 
At each duration, $R$ sampled spin configurations provide the features
\begin{equation}
 \widehat m_i=\frac1R\sum_{r=1}^{R}z_i^{(r)},\qquad
 \widehat c_{ij}=\frac1R\sum_{r=1}^{R}z_i^{(r)}z_j^{(r)},
 \label{eq:spinfeatures}
\end{equation}
with $z_i^{(r)}\in\{-1,+1\}$ and $i<j$. Features from separate anneals at the selected durations are concatenated. SQA supplies simulated samples; the QPU supplies hardware samples through the D-Wave Ising interface, after embedding the logical problem onto the processor connectivity~\cite{dwave2026parameters}.

Hardware runs use the D-Wave Advantage\_system4 processor (Pegasus topology). Each logical problem is mapped with a clique embedding (\texttt{minorminer.busclique}), and several disjoint copies of the problem are placed side by side on the chip, so that one submission evaluates one input per copy: ten copies of the 12-spin image reservoir (36 physical qubits each) and three copies of the 17-spin reservoir used for the two-qubit state families (51 physical qubits each), with chains of length 3 in both cases. The chain strength follows uniform torque compensation, capped at 2.0, the largest magnitude allowed by the extended coupling range, and automatic rescaling is disabled so that the programmed fields are not rescaled. In the quantum-state runs, the chain strength was mostly at this cap and otherwise 1.52 or 1.77. In the image runs, the mean fraction of broken chains was 0.29--0.39\% for BloodMNIST and 0.49--0.84\% for Fashion-MNIST.

SQA uses the path-integral annealing sampler of \texttt{dwave-samplers} (version 1.8.0) at a temperature of 18~mK. The sampler does not expose a number of Trotter slices, and none is set. In the image runs, the SQA counterpart of the QPU uses the linear schedule $A(s)=5\,\mathrm{GHz}\,(1-s)$ and $B(s)=6\,\mathrm{GHz}\,s$, with $20{,}000$ Monte Carlo sweeps per microsecond distributed over 101 schedule points, about 99 sweeps per point for the $0.5\,\mu\mathrm{s}$ anneal. In the quantum-state runs, SQA uses anneal durations between 0.05 and 1~ns with 20 reads.

\subsubsection{Digital implementation}
\label{sec:digitalreservoir}

The multi-basis encoding groups $\bm u_t$ into pairs, padding with one zero for an odd-length vector. Each data qubit stores two input coordinates in its $X$ and $Y$ components, giving $n_D=\lceil\dim(\bm u_t)/2\rceil$ data qubits before adding any auxiliaries. At unit input scale, each pair defines a single-qubit state through
\begin{align}
 (a_j,b_j)&=\frac{(u_{t,2j-1},u_{t,2j})}
 {\sqrt{2}\max(\|\bm u_t\|_2,10^{-8})},
 \label{eq:multibasiscoefficients}\\
 \rho_j&=\tfrac12(I+a_jX+b_jY),\qquad
 \rho_{\mathrm{in}}=\bigotimes_{j=1}^{n_D}\rho_j.
 \label{eq:multibasisencoding}
\end{align}
This multi-basis encoding places the input in the $X$ and $Y$ components of generally mixed qubit states. For the one-qubit target family, the reservoir contains three data qubits and three auxiliary qubits; for the two-qubit families, it contains nine data qubits. Each reconstruction example starts from a fresh preparation, with auxiliary qubits initialized in $\ket{0}$.
 
The encoded register passes through $V=4$ successive circuit blocks,
\begin{equation}
 U_v(\alpha)=\left[\bigotimes_{j=1}^{n_R}R_{z,j}(\alpha)\right]C_v,
 \qquad v=1,\ldots,4.
 \label{eq:digitalblock}
\end{equation}
Each $C_v$ contains four construction layers. A layer applies an $H$ or $S$ gate, chosen with equal probability, to a randomly selected qubit, followed by a CNOT on a random ordered pair of distinct qubits. Thus, each block contains four single-qubit Clifford gates and four CNOTs, followed by a parallel layer of $R_z(\alpha)$ rotations. The full reservoir therefore contains 16 Clifford construction layers. We use $\alpha=\pi/4$, with $R_z(\alpha)=\exp(-i\alpha Z/2)$. All gates remain fixed during readout training.
 
The two readouts extract features after each block from $\varrho^{(v)}=U_v\varrho^{(v-1)}U_v^\dagger$.

\emph{ZZ Measure.} The measured set is
\begin{equation}
 \mathcal O_{\mathrm{ZZ}}=\{Z_i\}\cup\{Z_iZ_j\}_{i<j},
 \label{eq:zzobservables}
\end{equation}
which gives $n_R+\binom{n_R}{2}$ features per block. The circuit can rotate information encoded along $X$ and $Y$ into observables accessible in the $Z$ basis.

\emph{Full-Pauli readout.} The measured set comprises all one- and two-qubit Pauli observables,
\begin{equation}
 \mathcal O_{\mathrm{full}}=\{P_i\}\cup\{P_iQ_j\}_{i<j},
 \label{eq:fullobservables}
\end{equation}
where $P,Q\in\{X,Y,Z\}$. This gives $3n_R+9\binom{n_R}{2}$ features per block. For both readouts, expectation values are computed directly from the simulated density matrices and concatenated across the four blocks.
 
\subsection{Benchmarks and evaluation protocol}
\label{sec:benchmarks}

The benchmarks cover three pure-state families, a thermal mixed-state family, and two image datasets. We specify the data and metrics for these tests, then describe the classical denoisers and the control comparison at equal observable counts.

\subsubsection{Quantum-state benchmarks}
\label{sec:quantumstates}

Quantum-state reconstruction requires a representation that retains both local observables and correlations between subsystems. For a system of $N$ qubits, the state is described by a density operator $\rho$ acting on a Hilbert space of dimension $d=2^N$. Physical density operators are Hermitian, positive semidefinite, and normalized to unit trace. A pure state has the form $\rho=\ket{\psi}\bra{\psi}$, with $\langle\psi|\psi\rangle=1$ and $\Tr(\rho^2)=1$, whereas a mixed state satisfies $\Tr(\rho^2)<1$~\cite{nielsen2010quantum}. The ground-state, circular, and correlated-error benchmarks use pure targets; an additional thermal TFIM benchmark tests reconstruction of mixed targets.

We express these states in the Pauli basis, whose elements are tensor products of the single-qubit operators $I$, $X$, $Y$, and $Z$. Denoting the $d^2-1$ nonidentity Pauli strings by $P_a$, the density operator can be written as
\begin{equation}
 \rho(\bm r)=\frac{1}{d}\left(I+\sum_{a=1}^{d^2-1}r_aP_a\right),
 \qquad r_a=\Tr(\rho P_a),
 \label{eq:pauli}
\end{equation}
where $\Tr(P_aP_b)=d\delta_{ab}$. The real vector $\bm r$ therefore specifies the state through expectation values of local Pauli operators and their products~\cite{nielsen2010quantum}. For a single qubit, it is the usual Bloch vector $(\langle X\rangle,\langle Y\rangle,\langle Z\rangle)$; for two qubits, its fifteen components include six local expectations and nine two-qubit correlations. Orthogonality of the basis gives
\begin{equation}
 \Tr(\rho^2)=\frac{1+\|\bm r\|_2^2}{d}.
 \label{eq:paulipurity}
\end{equation}
Thus, a pure state has $\|\bm r\|_2^2=d-1$. For one qubit, physical states fill the unit Bloch ball and pure states lie on its surface. For multiple qubits, a bound on the norm alone does not ensure positivity of the reconstructed density operator~\cite{nielsen2010quantum}.

The target families probe three different forms of structure: correlations determined by a Hamiltonian, a continuous curve in state space, and coherent errors acting jointly on two qubits. Related ensembles have been studied as quantum generative-learning tasks using denoising diffusion models~\cite{zhang2023quddpm}. Here, they provide parameterized targets for reconstructing individual states from corrupted Pauli vectors.

\emph{TFIM ground states.} The first family consists of ground states of the ferromagnetic transverse-field Ising model (TFIM). For an open chain, we use the convention
\begin{equation}
 H_{\mathrm{TFIM}}(g)
 =-J\sum_{i=1}^{N-1}Z_iZ_{i+1}
  -g\sum_{i=1}^{N}X_i,
 \label{eq:tfimtheory}
\end{equation}
where $J>0$ favors neighboring spins aligned along $Z$, while the transverse field $g\geq0$ favors polarization along $X$. These competing terms do not commute, so varying $g/J$ changes the ground-state correlations. In the thermodynamic limit, the uniform chain has a ferromagnetic phase for $g/J<1$ and a paramagnetic phase for $g/J>1$, separated by a quantum critical point at $g/J=1$~\cite{pfeuty1970ising}.

Our main reconstruction benchmark uses $N=2$ and $g/J\in[0,2]$. For this system, Eq.~\eqref{eq:tfimtheory} reduces to $H=-JZ_1Z_2-g(X_1+X_2)$. The target is a normalized ground-state eigenvector, represented by $\rho_0(g)=\ket{\psi_0(g)}\bra{\psi_0(g)}$. Its changing structure can be followed through the longitudinal correlation $\langle Z_1Z_2\rangle$ and transverse polarization $\langle X_i\rangle$. For $g>0$, this finite system exhibits a smooth crossover as the relative field strength increases; the critical ratio of the infinite chain serves as a reference for interpreting the regimes, rather than a phase transition in the two-qubit dataset~\cite{pfeuty1970ising}.

\emph{Circular single-qubit states.} The second family isolates state-space geometry through the states
\begin{equation}
 \ket{\psi(x)}=e^{-ixY}\ket{0}
             =\cos x\ket{0}+\sin x\ket{1}.
 \label{eq:circulartheory}
\end{equation}
This construction follows the circular ensemble considered in Ref.~\cite{zhang2023quddpm}. Its Pauli coordinates are
\begin{equation}
 \bm r(x)=\bigl(\sin 2x,\,0,\,\cos 2x\bigr),
 \label{eq:circularbloch}
\end{equation}
so the states lie on the great circle in the $X$--$Z$ plane of the Bloch sphere. The physical state is periodic in $x$ with period $\pi$, because $\ket{\psi(x+\pi)}=-\ket{\psi(x)}$ differs only by a global phase. Consequently, the interval $x\in[0,2\pi)$ used in our dataset traverses this circle twice. Resolving reconstruction fidelity along this family tests how performance depends on the orientation of the target Bloch vector.

\emph{Correlated coherent errors.} The third family follows the two-qubit construction of Ref.~\cite{zhang2023quddpm}. In our implementation, the reference state is
\begin{equation}
 \ket{\Psi}=\frac{\ket{00}+\ket{01}+\ket{11}}{\sqrt{3}},
 \label{eq:correlatedreference}
\end{equation}
and the individual targets are
\begin{equation}
 \ket{\Psi_G(\delta)}=e^{-i\delta G}\ket{\Psi},
 \qquad G\in\{X_1X_2,Z_1Z_2\}.
 \label{eq:correlatedtheory}
\end{equation}
We sample the $X_1X_2$ and $Z_1Z_2$ channels with equal probability and use $\delta\in[-\pi/3,\pi/3]$. Fidelity results from the two channels are pooled in each angle bin. The $X_1X_2$ rotation coherently mixes computational-basis amplitudes, whereas the $Z_1Z_2$ rotation changes the relative phases of components with different parity. Both act jointly on the two qubits, producing structured variations of the reference state. Because each transformation is unitary, every individual target remains pure; an average over different realizations can instead be mixed~\cite{nielsen2010quantum}.

For this last family, the coherent error is part of the target preparation. The reconstruction target is therefore $\rho_0=\ket{\Psi_G(\delta)}\bra{\Psi_G(\delta)}$, rather than the unrotated reference state. Across all three families, the denoiser is trained to recover the target Pauli vector after the additional stochastic corruption defined by Eq.~\eqref{eq:stateforward}. That forward process can produce mixed inputs even though the states to be recovered are pure.

\emph{Thermal mixed states.} The mixed-state benchmark uses thermal states of the TFIM,
\begin{align}
 \rho_{\beta,h}&=\frac{e^{-\beta H_{\mathrm{th}}(h)}}{\Tr[e^{-\beta H_{\mathrm{th}}(h)}]},
 \label{eq:thermalstate}\\
 H_{\mathrm{th}}(h)&=-J\sum_{i=1}^{N-1}X_iX_{i+1}-h\sum_{i=1}^{N}Z_i,
 \label{eq:thermalhamiltonian}
\end{align}
with open boundaries and inverse temperature $\beta$. This convention exchanges $X$ and $Z$ relative to Eq.~\eqref{eq:tfimtheory} and is related to it by a local Hadamard rotation on every qubit, under which the longitudinal field $h$ of Eq.~\eqref{eq:thermalhamiltonian} plays the role of the transverse field $g$ of Eq.~\eqref{eq:tfimtheory}, so that $h/J$ and $g/J$ are the same physical ratio. We retain the form of Eq.~\eqref{eq:thermalhamiltonian} because the thermal dataset was generated in it, and its Pauli coordinates therefore refer to this basis. At finite $\beta$, the Gibbs operator has full rank and represents a mixed target. Increasing $\beta$ favors lower-energy states, while varying $h/J$ changes the balance between interaction and field terms. We use $N=2$, $J=1$, $h/J\in\{0.5,1.0,1.5\}$, and $\beta\in\{0.5,1,2,3,4,5\}$, giving 18 target states on the field and inverse-temperature grid of Ref.~\cite{chen2024qgdm}. Here they extend the reconstruction task beyond pure targets, using the same Pauli representation without imposing purity on the reconstructed state.

Table~\ref{tab:protocol} summarizes the target families. We evaluate the five readouts on the main pure- and mixed-state benchmarks. The additional three-qubit TFIM benchmark compares ridge, SQA, and the QPU across the ferromagnetic and paramagnetic regimes (Appendix~\ref{app:tfimn3}).

\begin{table}[!tp]
 \caption{Quantum-state benchmarks. The main pure-state comparisons are resolved by target parameter. Thermal TFIM fidelity is resolved by corruption level. The $N=3$ ground-state extension reports the two magnetic regimes separately.}
 \label{tab:protocol}
 \begin{ruledtabular}
 \begin{tabular}{lcc}
 Family & $N$ & Range / grouping\\
 \hline
 TFIM ground & 2 & $g/J\in[0,2]$\\
 Circular & 1 & $x\in[0,2\pi)$\\
 Correlated errors & 2 & $\delta\in[-\pi/3,\pi/3]$\\
 TFIM thermal & 2 & 18 $(h/J,\beta)$ pairs\\
 TFIM extension & 3 & Ferro / para
 \end{tabular}
 \end{ruledtabular}
\end{table}

\subsubsection{Image benchmarks}
\label{sec:imagebenchmarks}

For each image dataset, the encoder of a frozen autoencoder maps each input image to a ten-dimensional latent vector. The autoencoder follows the architecture of Ref.~\cite{defalco2024quantumlatent} (Fig.~3 therein). Its convolutional encoder maps the $28\times28\times1$ input through three stride-2 convolutions with 64, 128, and 512 channels to a $3\times3\times512$ map, followed by linear layers $4608\to1024\to10$; the decoder mirrors the encoder with transposed convolutions and a tanh output. All layers use SiLU activations, and the latent vector is bounded as $0.5\tanh(\cdot)$. The BloodMNIST autoencoder is trained with Adam (learning rate $10^{-3}$, cosine annealing) for 60 epochs with batch size 128, a mean-squared-error loss, and horizontal-flip augmentation. These vectors form the clean inputs $\bm x_0$ to the Gaussian forward process in Eq.~\eqref{eq:classicalforward}.

\emph{Fashion-MNIST.} We use grayscale images of clothing and accessories from Fashion-MNIST~\cite{xiao2017fashion}.

\emph{BloodMNIST.} We use $28\times28$ blood-cell images from the dataset of Acevedo \textit{et al.}~\cite{acevedo2020blood}, distributed through MedMNIST~\cite{yang2023medmnist} and converted to grayscale.

\subsubsection{Evaluation protocol and metrics}
\label{sec:metrics}

\emph{Data splits and validation.} Every benchmark is repeated over three data seeds, and within each benchmark all evaluated models share the same data split for a given seed. Quantum-state reconstruction uses 600 training, 200 validation, and 200 test pairs per seed (1,000 pairs), and image generation uses 1,800 training, 600 validation, and 600 test images per seed (3,000 images). Preprocessing is fitted on the training set, the ridge penalty is selected on the validation set, and the test set is reserved for evaluation.

\emph{Experimental settings.} The pure-state annealing benchmarks use 20 reads per duration. The BloodMNIST SQA protocol uses a linear schedule, an annealing parameter of $0.5\,\mu\mathrm{s}$, eight reads, field scale 2.0, and coupling scale 0.5. The annealing parameter specifies the simulation protocol.

Each BloodMNIST model generates 3,000 images per metric evaluation. Digital metrics are averaged over five circuit draws per data seed before aggregation across seeds. Classical ridge and SQA use one realization per seed for Fashion-MNIST.

\emph{Quantum-state metrics.} Quantum-state reconstruction is evaluated after the physical-state projection described in Sec.~\ref{sec:readouttraining}. We use squared Uhlmann fidelity~\cite{uhlmann1976transition},
\begin{equation}
 F(\rho_0,\widehat\rho_0)=
 \left[\Tr\sqrt{\sqrt{\rho_0}\widehat\rho_0\sqrt{\rho_0}}\right]^2,
 \label{eq:fidelity}
\end{equation}
which reduces to $\bra{\psi_0}\widehat\rho_0\ket{\psi_0}$ for the pure-state subset of the benchmarks~\cite{nielsen2010quantum}. For the pure-state curves, within each parameter bin, fidelities are averaged first over test examples and then over the three data seeds. Error bars in Fig.~\ref{fig:overview}(e)--(g) show the sample standard deviation of the seed means divided by $\sqrt{3}$. For thermal states, the global score weights the six reported corruption levels equally [Eq.~\eqref{eq:mixedcorruptionaverage}]. The global score and the corruption-resolved fidelity curves are reported with sample standard deviations across data seeds.
 
\emph{Image metrics.} Image generation is assessed by Fr\'echet Inception Distance (FID)~\cite{heusel2017fid} and Kernel Inception Distance (KID)~\cite{binkowski2018kid}. Lower values indicate closer agreement with reference images in the evaluation feature space. We compute the distances against features of the real test images and display KID multiplied by $10^3$. For BloodMNIST, sample standard deviations are across seeds, with KID subset variability excluded from the seed-level replication. For Fashion-MNIST, the reported QPU standard deviations are $1.422$ for FID and $1.37\times10^{-3}$ for KID; error bars represent variability across the stated data-seed repetitions. Appendix~\ref{app:statistics} reports exploratory paired comparisons with ridge and their sensitivity to test assumptions and multiple comparisons.

\subsubsection{Classical baselines and controlled comparisons}
\label{sec:additionalprotocol}

\emph{Classical ridge.} The baseline uses the noisy representation and its time embedding as the input to Eq.~\eqref{eq:readout}. This establishes the performance of a regularized linear denoiser against which we evaluate the effect of adding reservoir features.

\emph{MLP denoiser.} A trained multilayer perceptron (MLP) supplies the clean prediction directly from the classical inputs. It is evaluated once for state reconstruction and at every reverse step for image generation. This comparison examines whether the digital reservoir readouts remain competitive against a nonlinear classical denoiser. Appendix~\ref{app:mlp} specifies the network and the comparison protocol.

\emph{Matched feature counts.} We compare digital readouts with equal observable counts to examine the effect of observable composition at a fixed feature dimension. The standard ZZ readout retains the set $\mathcal O_{\mathrm{ZZ}}$ in Eq.~\eqref{eq:zzobservables}. The control, denoted \emph{feature-matched Pauli}, uses a restricted collection of single- and two-qubit Pauli observables drawn from $\mathcal O_{\mathrm{full}}$ in Eq.~\eqref{eq:fullobservables}, with the same number of expectation values per circuit block as ZZ:
\begin{equation}
 |\mathcal O_{\mathrm{P,matched}}|
 =|\mathcal O_{\mathrm{ZZ}}|
 =n_R+\binom{n_R}{2}.
 \label{eq:matchedobservables}
\end{equation}
This comparison varies the measured Pauli axes and pair types while holding the feature dimension fixed.
For $n_R=6$, both reduced readouts provide 21 expectations per block, or 84 across the four blocks; for $n_R=9$, they provide 45 per block, or 180 in total. The full-Pauli implementation supplies 153 or 351 expectations per block (612 or 1404 across four blocks), respectively. The matched subset is constructed by assigning one of $X$, $Y$, or $Z$ to each individual qubit, balancing the three axes across the register. Likewise, each unordered qubit pair contributes exactly one two-qubit correlator, with its Pauli type distributed as uniformly as possible across $XX$, $XY$, $XZ$, $YX$, $YY$, $YZ$, $ZX$, $ZY$, and $ZZ$. Consequently, the six-qubit register uses two single-qubit observables of each axis and distributes 15 pair correlators among the nine types (one or two instances of each type); the nine-qubit register uses three single-qubit observables of each axis and four pair correlators of each type. The observable assignment is generated once for each pair $(n_R,d)$, where $d$ denotes the circuit draw, using its associated draw seed, and is then cached. Subsequent evaluations with the same $(n_R,d)$ reuse the identical qubit-axis and pair-type assignments; observables are not resampled at each evaluation. Different draws may have different assignments. The results label this restricted readout \emph{Pauli (matched)}. Matching the output dimension does not, by itself, equalize the hardware measurement settings or the sampling cost of estimating noncommuting observables.

The matched-observable and MLP comparisons cover the same four quantum-state families and both image datasets. Sections~\ref{sec:matchedresults} and~\ref{sec:nonlinearresults} report their means and sample standard deviations across three seeds.

These comparisons are descriptive, and three seeds do not support robust claims of statistical significance. Reproducing the matched Pauli experiment also requires specifying the draw seeds or supplying the cached observable assignments.
 
\section{Results}
\label{sec:results}
 
In this section, we present the results obtained with the classical ridge baseline and the four reservoir-based denoisers. We begin with quantum-state reconstruction, first for the three pure-state families, where we resolve the fidelity along each target parameter and examine the effect of the annealing settings, and then for the thermal mixed states. Next, we present the synthetic images generated for Fashion-MNIST and BloodMNIST and compare their quality through FID and KID. Finally, we report the controlled comparisons, in which digital readouts with the same number of observables are used to examine the role of which observables are measured, and a multilayer perceptron provides a nonlinear classical reference.

\subsection{Quantum-state reconstruction}

We report reconstruction fidelity for the TFIM ground states, circular states, and correlated-error targets, followed by the thermal mixed-state benchmark.

\subsubsection{Pure states}
 
\begin{figure*}[t]
\centering
\includegraphics[width=\textwidth]{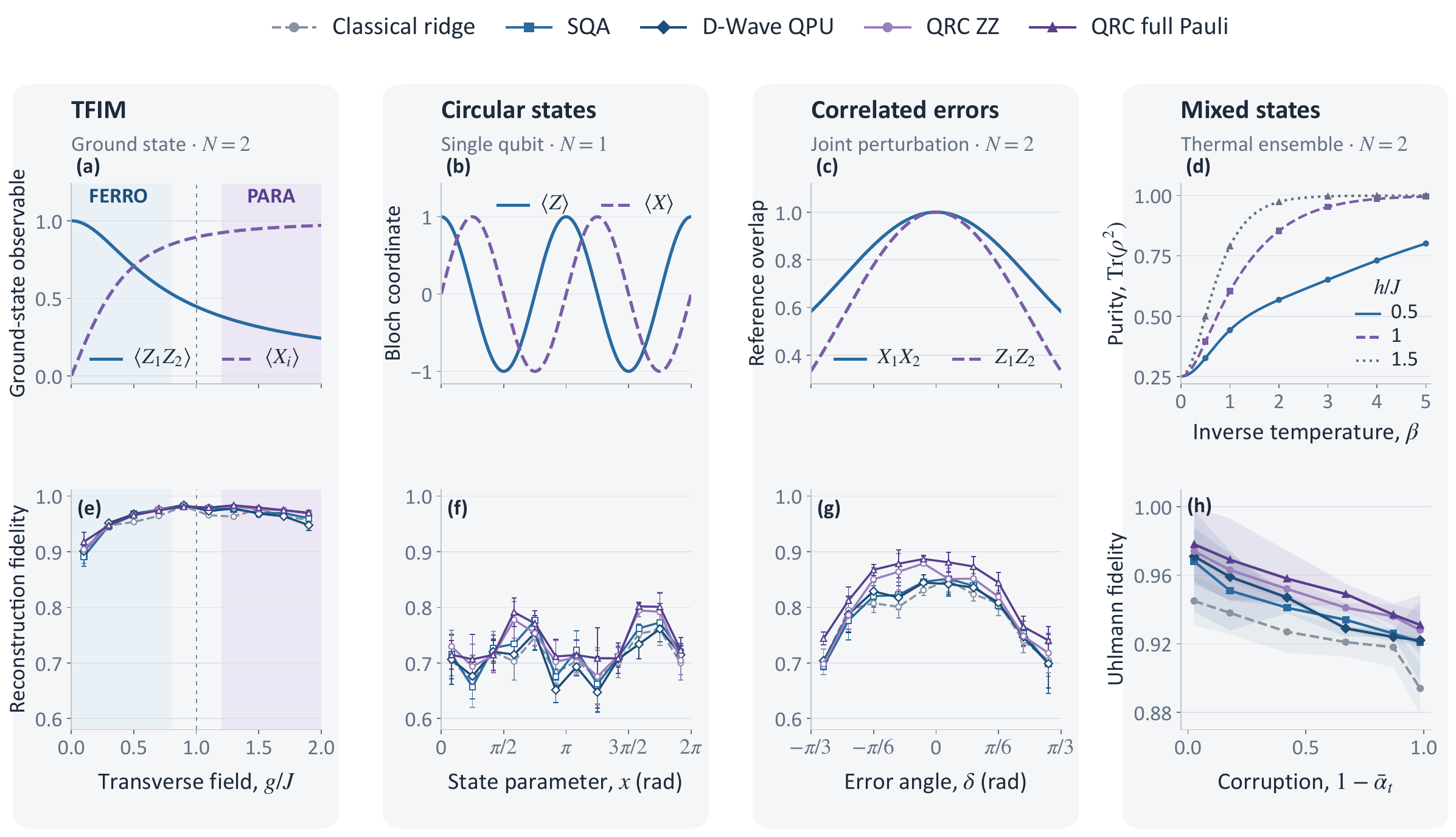}
\caption{Target-state structure and reconstruction. Panels (a)--(c) show TFIM observables, circular-state Bloch coordinates, and correlated-error overlaps with the unperturbed reference. Panels (e)--(g) show fidelity using 10, 12, and 10 equal-width parameter bins, respectively. Points are means across three seeds; error bars are standard errors of those means. TFIM shading marks reference regimes of the finite two-qubit system. Panel (d) shows the exact thermal-state purity for $N=2$, $J=1$, and $h/J=0.5,1,1.5$; markers identify the six dataset temperatures, and curves include the maximally mixed limit at $\beta=0$. Panel (h) shows squared Uhlmann fidelity versus corruption for mixed targets, with sample standard deviations across seeds. Its horizontal axis and uncertainty convention differ from panels (e)--(g). Lines guide the eye.}
\label{fig:overview}
\end{figure*}

Figure~\ref{fig:overview}(a)--(c),(e)--(g) relates the target-state structure to the fidelity obtained by the five readouts. To summarize the parameter-resolved curves without weighting densely populated parameter regions more heavily, Table~\ref{tab:state_results} reports the arithmetic mean of the $B$ bin fidelities,
\begin{equation}
 \overline F_{\mathrm{bins}}=\frac{1}{B}\sum_{b=1}^{B}\overline F_b,
 \label{eq:binaverage_results}
\end{equation}
where $\overline F_b$ is the fidelity averaged over the test examples whose target parameter lies in bin $b$ and then over the three data seeds, as in Fig.~\ref{fig:overview}(e)--(g).
Each parameter interval thus contributes equally irrespective of its number of test examples. All five readouts use this averaging convention.
 
\emph{TFIM ground states.} For the two-qubit chain, the classical baseline already reaches a mean fidelity of $0.9566$, leaving comparatively little room for improvement. SQA and QPU features raise this mean to $0.9618$ and $0.9610$, respectively, while the digital ZZ and full-Pauli readouts reach $0.9653$ and $0.9673$. Figure~\ref{fig:overview}(e) shows that the high-fidelity reconstruction extends across the sampled field range rather than being restricted to one magnetic regime. Because this is a finite two-qubit system, the shaded ferromagnetic and paramagnetic regions provide physical context for a crossover, not evidence of a finite-size phase transition. The modest gains should therefore be interpreted against the strong baseline rather than as a large change in reconstruction performance.
 
\emph{Circular single-qubit states.} Fidelity depends appreciably on the state parameter [Fig.~\ref{fig:overview}(f)]. SQA improves the bin-averaged mean from $0.7095$ to $0.7195$, whereas the QPU mean is $0.7065$: improvements in some angular intervals do not translate into an improvement over the full circle. The digital ZZ and full-Pauli readouts obtain $0.7298$ and $0.7388$, respectively. This angular variation illustrates why parameter-resolved curves are needed alongside the global scores: the same feature map can be more useful for some state orientations than for others.
 
\emph{Correlated coherent errors.} This family exhibits the largest mean gain for the digital full-Pauli implementation. Its fidelity increases from $0.7860$ for ridge to $0.8292$, a gain of $4.32$ percentage points, compared with $0.8064$ for ZZ. SQA and QPU produce smaller mean changes, to $0.7902$ and $0.7913$. The comparison between digital observables suggests that the measured feature representation matters for this two-qubit task. It does not, by itself, determine whether the full-Pauli gain comes from the inclusion of transverse observables, the larger feature dimension, or both; those factors change together in the present implementations.
 
\begin{figure*}[t]
\centering
\includegraphics[width=0.88\textwidth]{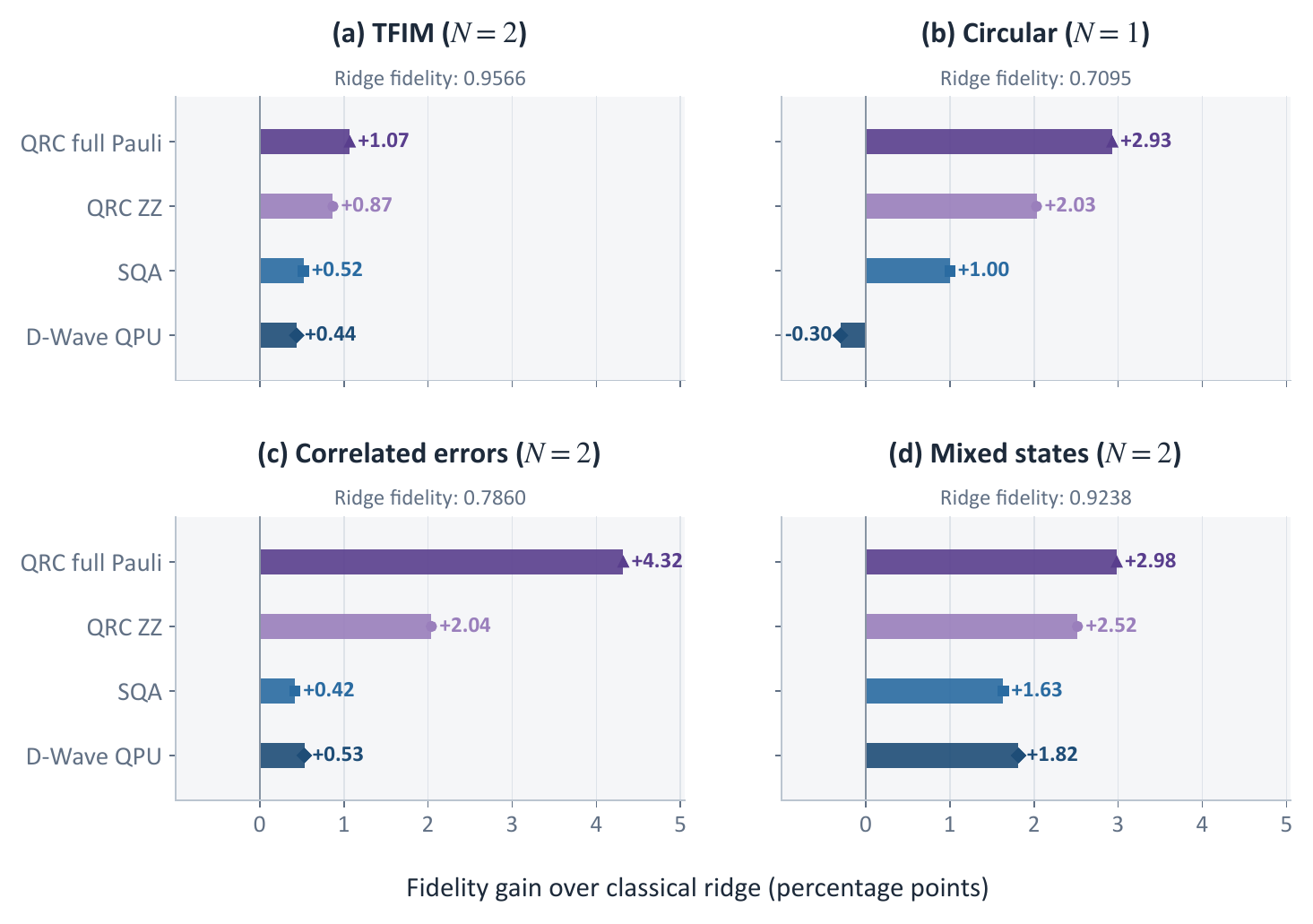}
\caption{Mean fidelity gains over classical ridge for (a) TFIM, (b) circular, (c) correlated-error, and (d) thermal mixed states. Values are $100(\overline F_m-\overline F_{\mathrm{ridge}})$ in percentage points. Panels (a)--(c) use the equal-parameter-bin means in Table~\ref{tab:state_results}; panel (d) uses the equal-corruption means in Eq.~\eqref{eq:mixedcorruptionaverage}. Positive values indicate improvement. The reference ridge fidelity is shown above each panel. Paired-gain uncertainties are not inferred from the separate standard deviations of the methods.}
\label{fig:globalgains}
\end{figure*}

Figure~\ref{fig:globalgains} collects the mean differences relative to classical ridge for the pure-state families and the mixed-state extension considered below. The improvement of the digital full-Pauli mean is consistent across these four benchmarks, whereas the effect of the annealing features is more dependent on the target family. Paired tests and confidence intervals for these differences are given in Appendix~\ref{app:statistics}, Table~\ref{tab:statspure}.
 
\begin{table*}
\caption{Mean reconstruction fidelity $\pm$ sample standard deviation across three seed-level averages. TFIM, circular, and correlated-error results give equal weight to parameter bins [Eq.~\eqref{eq:binaverage_results}]; mixed-state results give equal weight to the six corruption levels [Eq.~\eqref{eq:mixedcorruptionaverage}] and use squared Uhlmann fidelity. TFIM and mixed-state results use $N=2$; the $N=3$ TFIM comparison is in Appendix~\ref{app:tfimn3}. Boldface marks the largest mean in each benchmark column. These are standard deviations of global seed averages, distinct from the bin-level SEM in Fig.~\ref{fig:overview}(e)--(g).}
\label{tab:state_results}
\begin{ruledtabular}
\begin{tabular}{lcccc}
Readout & TFIM & Circular & Correlated errors & Mixed states\\
\hline
Classical ridge & $0.9566 \pm 0.0061$ & $0.7095 \pm 0.0153$ & $0.7860 \pm 0.0178$ & $0.9238 \pm 0.0056$ \\
SQA & $0.9618 \pm 0.0069$ & $0.7195 \pm 0.0228$ & $0.7902 \pm 0.0255$ & $0.9402 \pm 0.0086$ \\
D-Wave QPU & $0.9610 \pm 0.0073$ & $0.7065 \pm 0.0123$ & $0.7913 \pm 0.0210$ & $0.9420 \pm 0.0011$ \\
Digital QRC (ZZ) & $0.9653 \pm 0.0054$ & $0.7298 \pm 0.0167$ & $0.8064 \pm 0.0135$ & $0.9490 \pm 0.0044$ \\
Digital QRC (full Pauli) & $\mathbf{0.9673} \pm 0.0039$ & $\mathbf{0.7388} \pm 0.0118$ & $\mathbf{0.8292} \pm 0.0114$ & $\mathbf{0.9537} \pm 0.0022$ \\
\end{tabular}
\end{ruledtabular}
\end{table*}
 
The $N=3$ TFIM extension (Appendix~\ref{app:tfimn3}) provides a further, but still small-system, check of the reconstruction behavior. In the paramagnetic regime, the QPU and SQA means reach $0.99793$ and $0.99763$, compared with $0.98360$ for ridge. In the ferromagnetic regime, the corresponding values are $0.94670$, $0.93980$, and $0.94157$, with greater variation between seeds. The contrast indicates sensitivity to the target-state regime.
 
\begin{figure*}[!tp]
\centering
\includegraphics[width=\textwidth]{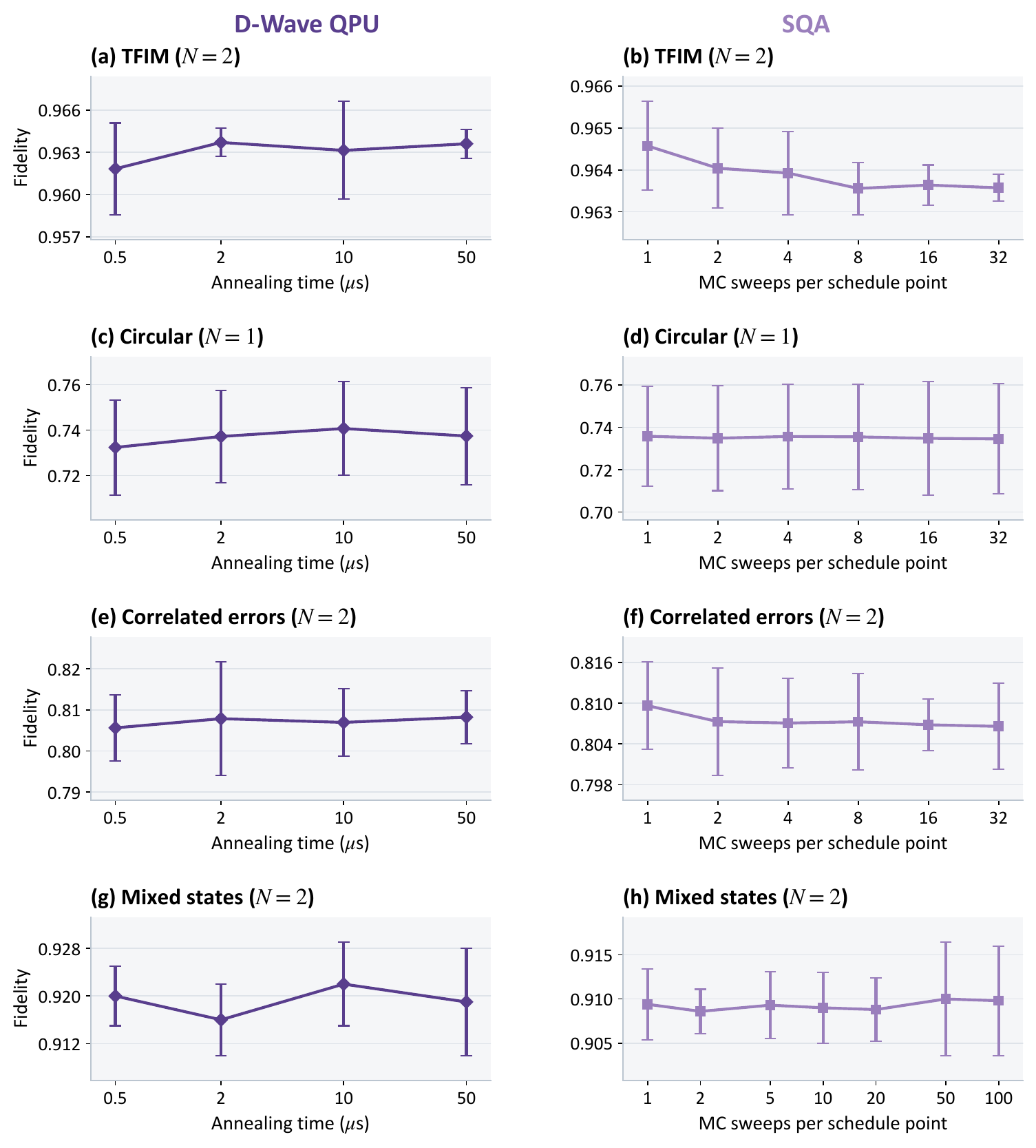}
\caption{Reconstruction fidelity versus annealing settings for TFIM ground states, circular states, correlated-error targets, and thermal mixed states (rows from top to bottom). Left panels show D-Wave QPU annealing durations; right panels show SQA Monte Carlo sweeps per schedule point. Curves and error bars show means and standard deviations across three seeds. Pure-state SQA counts are $1,2,4,8,16,32$, whereas mixed-state counts are $1,2,5,10,20,50,100$. Horizontal axes are logarithmic, and vertical scales differ between panels. QPU duration and SQA sweep count are different controls and are not equivalent evolution times. Each point uses the reservoir features of a single setting, whereas the results in Table~\ref{tab:state_results} concatenate features from several annealing durations, so the two are not directly comparable.}
\label{fig:annealduration}
\end{figure*}

The annealing-setting study in Fig.~\ref{fig:annealduration} does not reveal a uniform improvement from increasing the anneal duration or the number of SQA sweeps. The circular-state QPU curve has a modest intermediate-duration maximum, whereas the TFIM and correlated-error results vary less across the tested settings. In interpreting these panels, a physical QPU anneal duration must be distinguished from the number of Monte Carlo sweeps used in SQA: they are independent protocol parameters and cannot be read as equivalent physical times.
 
\subsubsection{Mixed states}
\label{sec:mixedresults}
 
The thermal TFIM experiment extends the reconstruction task to density operators with nonunit purity. Figure~\ref{fig:overview}(d) shows how the exact target purity changes with inverse temperature and field, while panel (h) resolves reconstruction fidelity by the strength of the additional corruption. The target is the mixed Gibbs state itself; the readout is not trained to recover an associated pure state. Table~\ref{tab:state_results} summarizes the six corruption-resolved means with equal weights,
\begin{equation}
 \overline F_{\mathrm{corr}}=\frac{1}{6}\sum_{b=1}^{6}\overline F_b,
 \label{eq:mixedcorruptionaverage}
\end{equation}
where $\overline F_b$ now denotes the mean fidelity at the $b$th reported corruption level.
This definition is an average over reported corruption levels, not a sample-count-weighted average over test examples.
 
The classical mean fidelity is $0.9238$, compared with $0.9402$ for SQA and $0.9420$ for the QPU. The digital ZZ and full-Pauli readouts reach $0.9490$ and $0.9537$, corresponding to improvements of approximately $2.52$ and $2.98$ percentage points over ridge. Fidelity generally decreases as the input corruption increases [Fig.~\ref{fig:overview}(h)], and the relative ordering of QPU and SQA changes along that axis. Thus, the global gains summarize recovery across multiple noise strengths rather than indicating identical improvements for each corruption level.
 
The paired comparisons in Appendix~\ref{app:statistics} provide a qualified statistical perspective. With three paired data seeds, the full-Pauli and SQA gains pass the within-benchmark Holm correction for the paired $t$ test ($p=0.0326$ and $p=0.0332$), whereas ZZ and QPU do not ($p=0.0560$ in both cases). None passes the exact paired sign-flip test, so the nominal significance rests on parametric assumptions that three repetitions cannot verify.
 
For these thermal targets, the QPU fidelity in Fig.~\ref{fig:annealduration}(g) is highest at $10\,\mu\mathrm{s}$ among the durations tested, but there is no monotonic improvement with duration. The SQA results are similarly insensitive to increased sweeps relative to their seed-to-seed variation [Fig.~\ref{fig:annealduration}(h)].

\FloatBarrier
\subsection{Synthetic image generation}
\label{sec:imageresults}

We show images sampled with each denoiser and compare FID and KID for Fashion-MNIST and BloodMNIST.

\subsubsection{Fashion-MNIST}
 
\begin{figure*}
\centering
\includegraphics[width=\textwidth]{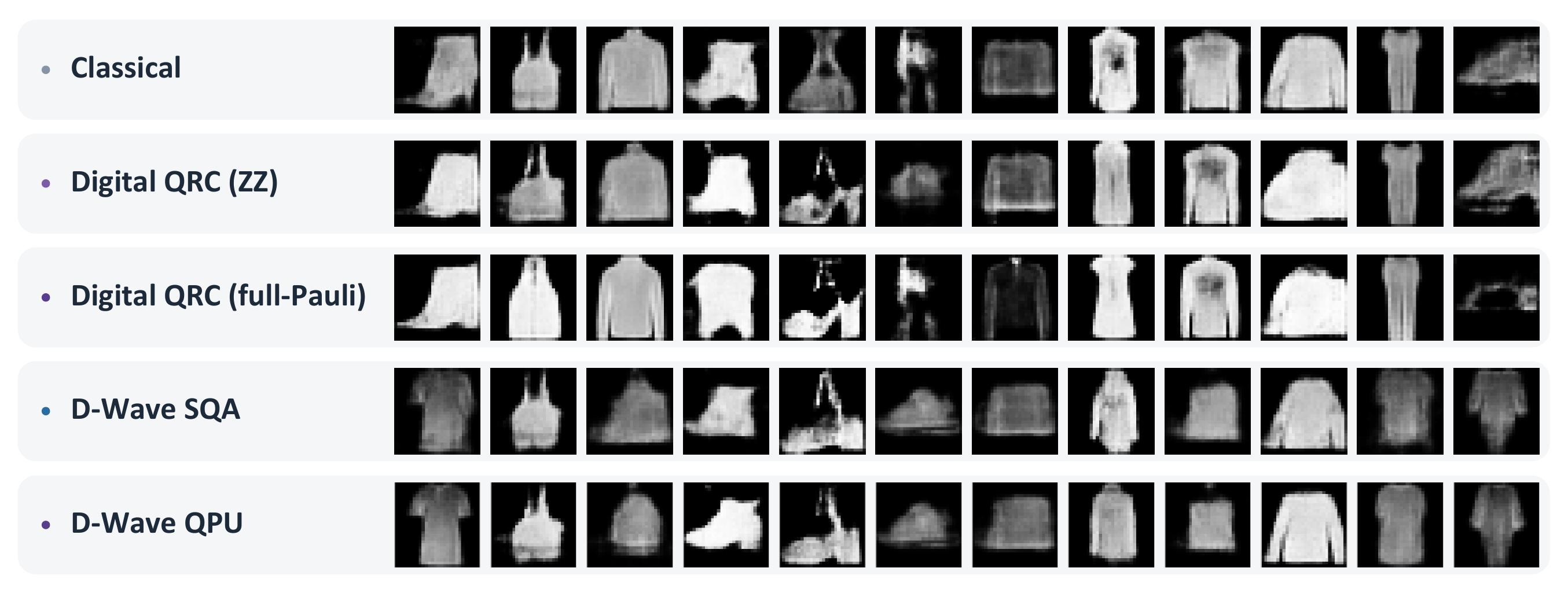}
\caption{Generated Fashion-MNIST samples from classical ridge, digital QRC with ZZ and full-Pauli observables, SQA, and the D-Wave QPU. Each row contains 12 samples from one realization. The rows illustrate generated outputs.}
\label{fig:fashionsamples}
\end{figure*}

\begin{figure*}
\centering
\includegraphics[width=\textwidth]{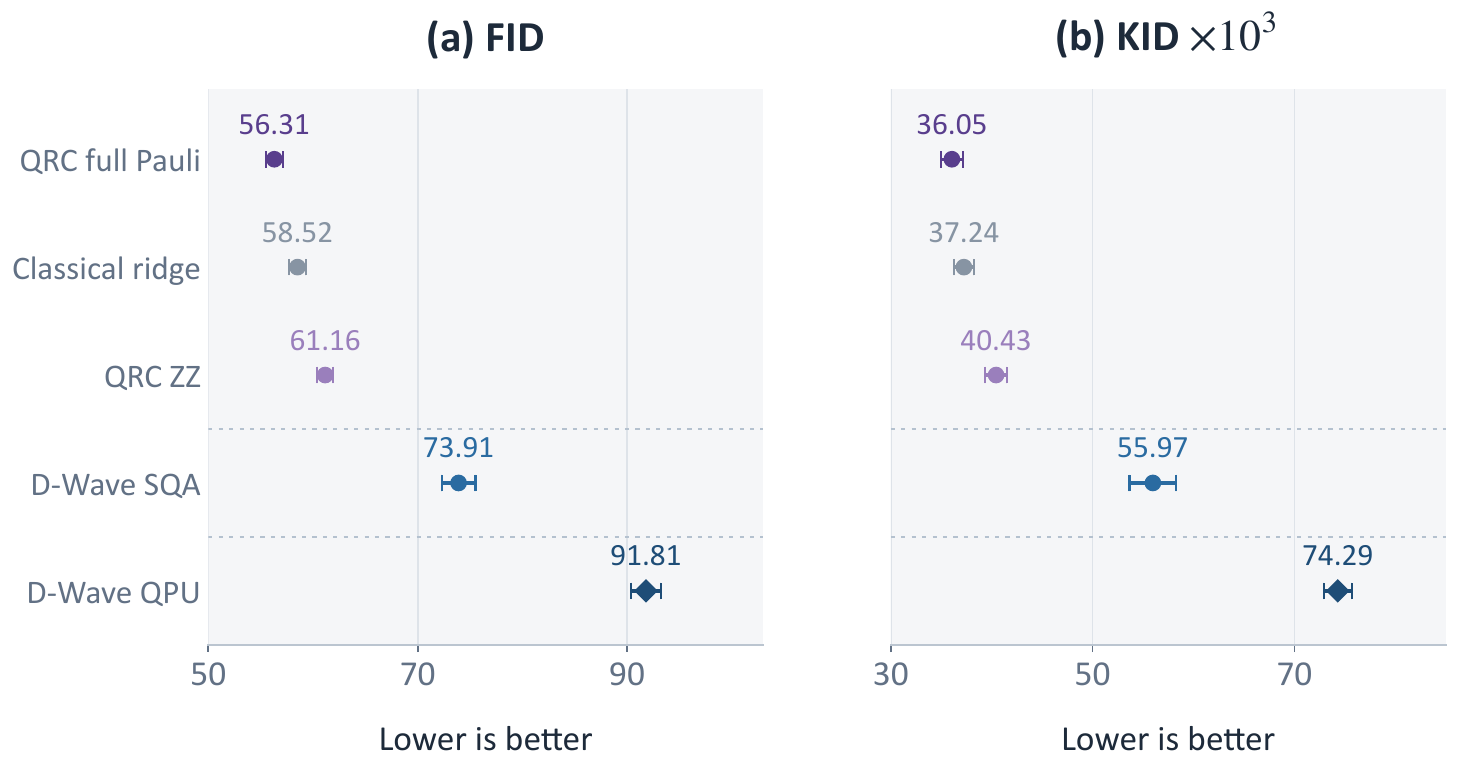}
\caption{Fashion-MNIST image-quality metrics by model. Points show FID and KID, with reported standard deviations as error bars. Metrics are reported across three data seeds for all five readouts; digital circuit realizations are averaged within each seed. Diamonds indicate the QPU metrics, with reported standard deviations of $1.422$ for FID and $1.37$ on the displayed KID scale. KID is multiplied by $10^3$. Lower values are better.}
\label{fig:fidkid}
\end{figure*}

Figure~\ref{fig:fashionsamples} shows Fashion-MNIST samples generated by each denoiser. Figure~\ref{fig:fidkid} compares the resulting FID and KID values. Full Pauli gives the lowest mean FID ($56.31$) and KID ($36.05\times10^{-3}$), compared with $58.52$ and $37.24\times10^{-3}$ for classical ridge. The ZZ readout, despite using additional reservoir features, is worse than ridge on both metrics ($61.16$ and $40.43\times10^{-3}$). The improvement is therefore not a generic consequence of augmenting the readout with reservoir observables.
 
SQA yields FID $73.91$ and KID $55.97\times10^{-3}$, while the QPU yields $91.81$ and $74.29\times10^{-3}$. Both annealing readouts therefore run within iterative latent generation but underperform ridge on this benchmark. Exploratory paired tests are tabulated in Appendix~\ref{app:statistics}, Table~\ref{tab:statsfashion}.
 
\subsubsection{BloodMNIST}
\label{sec:bloodresults}
 
\begin{figure*}[!tp]
\centering
\includegraphics[width=\textwidth]{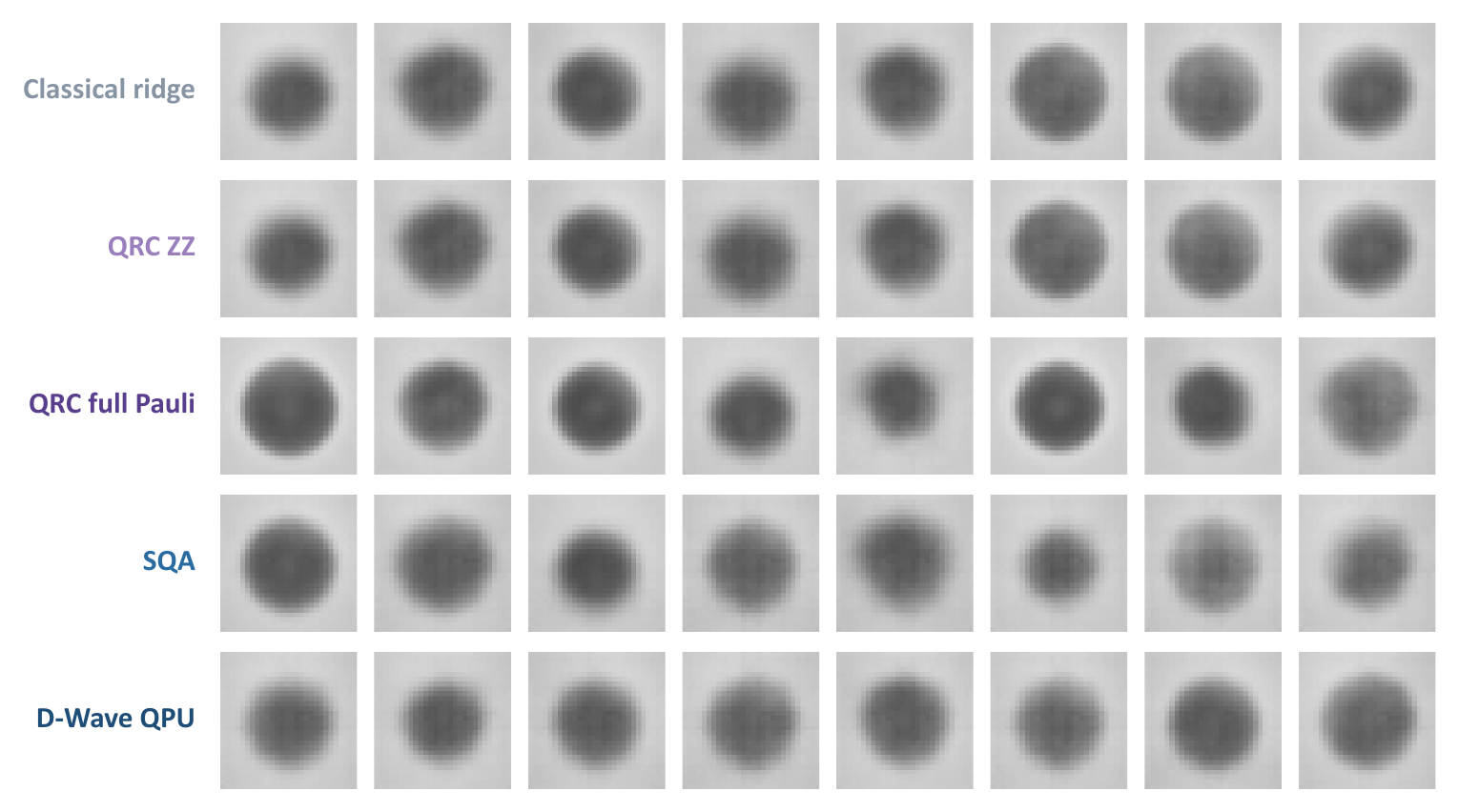}
\caption{Generated BloodMNIST examples from classical ridge, QRC ZZ, QRC full Pauli, SQA, and the D-Wave QPU. Each row shows the first eight saved outputs from seed 0 (circuit realization 0 for QRC). Pixel values are displayed on the same grayscale range.}
\label{fig:bloodsamples}
\par\vspace{12pt}
\includegraphics[width=\textwidth]{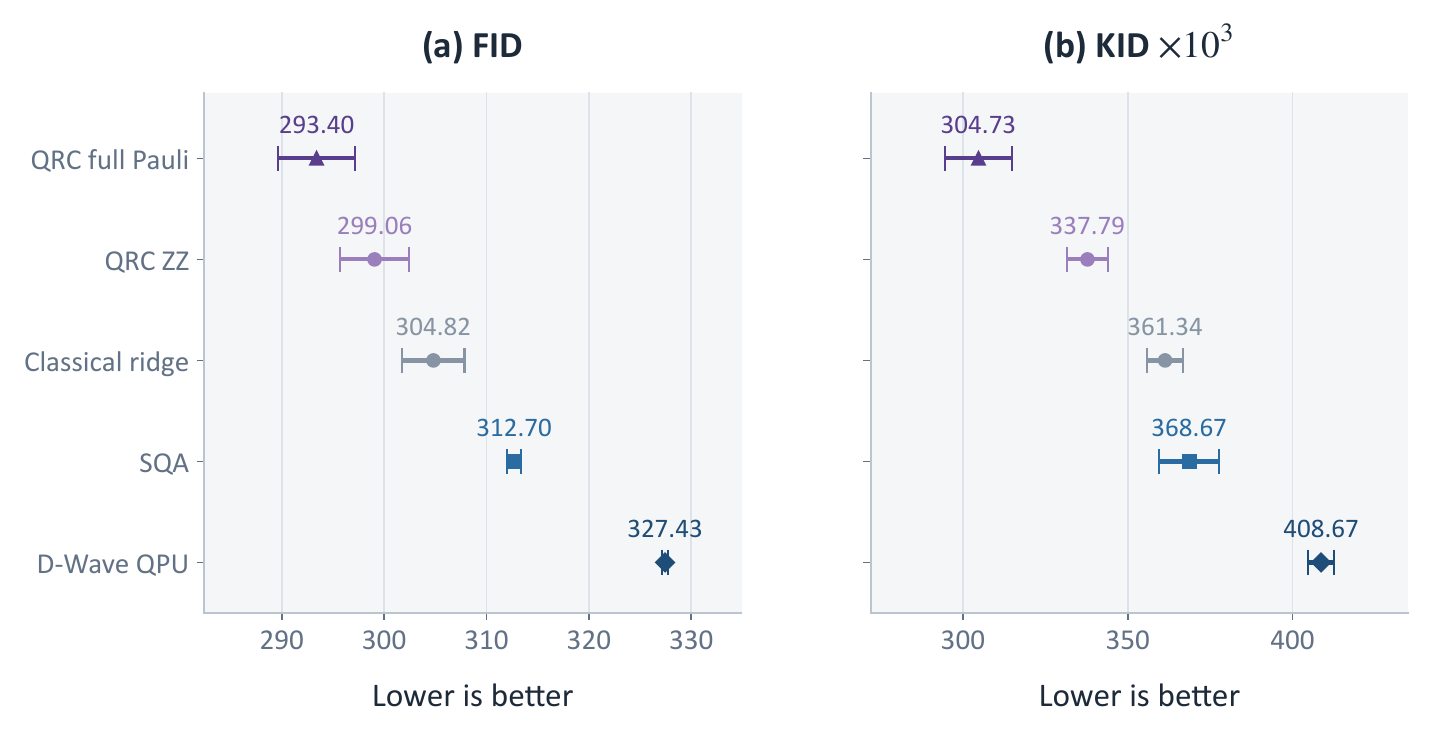}
\caption{BloodMNIST generation metrics, computed from 3,000 generated images per evaluation. Lower FID and KID indicate better agreement with the reference test images. All five models are means across three data seeds; digital metrics are first averaged over five circuit realizations within each seed. Error bars show sample standard deviations of the seed means. KID is multiplied by $10^3$.}
\label{fig:bloodmetrics}
\end{figure*}

Figure~\ref{fig:bloodsamples} shows BloodMNIST samples generated by each denoiser. Figure~\ref{fig:bloodmetrics} compares the resulting FID and KID values, computed from 3,000 generated images per evaluation. The mean FID values are $293.40$ (full Pauli), $299.06$ (ZZ), $304.82$ (ridge), $312.70$ (SQA), and $327.43$ (QPU); the corresponding KID values, multiplied by $10^3$, are $304.73$, $337.79$, $361.34$, $368.67$, and $408.67$. Thus, full Pauli reduces the mean FID relative to ridge by $11.41$ and KID by $56.61\times10^{-3}$, while neither annealing readout improves the classical mean. The ordering is the same for both image metrics.
 
In the paired $t$ tests with Holm correction across eight comparisons, the QPU's higher FID and KID relative to ridge yield adjusted $p$ values of $0.0360$ and $0.0127$; the digital improvements and SQA differences do not pass the same correction. However, none of the comparisons passes the exact paired sensitivity test with three seeds (Appendix~\ref{app:statistics}).
 
 \FloatBarrier
\subsection{Controlled comparisons}

We first compare ZZ and restricted Pauli readouts with the same number of observables. We then compare these digital readouts with a denoiser based on a classical MLP.

\subsubsection{Comparison at matched feature counts}
\label{sec:matchedresults}
 
The unrestricted full-Pauli readout used in the preceding results increases both the variety and the number of measured observables relative to ZZ. To assess whether a larger feature vector alone explains the observed differences, Table~\ref{tab:matchedcontrols} compares ZZ with a restricted Pauli readout that has the same number of expectation values. The latter is labeled \emph{Pauli (matched)} throughout, to distinguish it from the unrestricted full-Pauli implementation in Table~\ref{tab:state_results} and Figs.~\ref{fig:fidkid} and~\ref{fig:bloodmetrics}. In the matched control, one observable is retained per qubit and per unordered qubit pair; the single-qubit axes and nine two-qubit Pauli types are balanced as far as the available counts allow (Sec.~\ref{sec:additionalprotocol}). With the same output-feature dimension, differences in performance cannot be explained by the observable count alone, although the measurement cost of individual observables remains relevant.
 
\begin{table*}
\caption{Feature-count control for digital QRC. Both readouts use the same observable count: 21 per block for six reservoir qubits (84 across four blocks) and 45 per block for nine qubits (180 across four blocks). The unrestricted full-Pauli readout (Table~\ref{tab:state_results}) is not included in this matched-count table. Entries are means $\pm$ sample standard deviations across three seeds. Fidelity is higher-is-better; FID and KID are lower-is-better, with KID multiplied by $10^3$. Boldface indicates the better mean in each row, not statistical significance.}
\label{tab:matchedcontrols}
\begin{ruledtabular}
\begin{tabular}{llcc}
Benchmark & Metric & Digital QRC (ZZ) & Digital QRC (Pauli, matched) \\
\hline
TFIM ground ($N=2$) & Fidelity & $0.9653\pm0.0054$ & $\mathbf{0.9674}\pm0.0022$ \\
Circular ($N=1$) & Fidelity & $0.7298\pm0.0167$ & $\mathbf{0.7327}\pm0.0311$ \\
Correlated errors ($N=2$) & Fidelity & $0.8064\pm0.0135$ & $\mathbf{0.8339}\pm0.0128$ \\
TFIM thermal ($N=2$) & Fidelity & $\mathbf{0.9490}\pm0.0044$ & $0.9310\pm0.0051$ \\
\hline
Fashion-MNIST & FID & $\mathbf{61.16}\pm0.76$ & $62.68\pm1.46$ \\
Fashion-MNIST & KID $\times10^3$ & $\mathbf{40.43}\pm1.06$ & $40.47\pm1.86$ \\
BloodMNIST & FID & $299.06\pm3.33$ & $\mathbf{279.67}\pm4.26$ \\
BloodMNIST & KID $\times10^3$ & $337.79\pm6.32$ & $\mathbf{297.56}\pm12.33$ \\
\end{tabular}
\end{ruledtabular}
\end{table*}
 
For correlated-error states, the feature-matched Pauli mean is $0.8339$, compared with $0.8064$ for ZZ, a difference of approximately 2.75 fidelity percentage points despite identical numbers of readout observables. The corresponding differences for circular and TFIM ground states are smaller ($0.0029$ and $0.0021$ in fidelity), whereas ZZ has the higher thermal mean ($0.9490$ versus $0.9310$). Image-generation results are likewise dataset dependent: the reduced Pauli readout gives higher FID and KID than ZZ on Fashion-MNIST, but lower distances on BloodMNIST (FID $279.67$ versus $299.06$, and KID $297.56\times10^{-3}$ versus $337.79\times10^{-3}$). Thus, a larger feature count is not necessary for a Pauli-based readout to improve the observed mean on some tasks, but neither is the Pauli composition uniformly beneficial.
 
\subsubsection{Comparison with an MLP denoiser}
\label{sec:nonlinearresults}
 
The feature-count comparison addresses the composition of the digital readout, while a nonlinear classical predictor provides a complementary reference for the usefulness of those features. Table~\ref{tab:mlpcontrols} compares the MLP denoiser, evaluated at every reverse step for image generation, with the ZZ and feature-matched Pauli readouts of Table~\ref{tab:matchedcontrols}. The MLP uses two hidden layers with SiLU activations and a width selected on the validation split; its architecture is described in Appendix~\ref{app:mlp}. The comparison evaluates mean performance without matching model capacity, training effort, or total computational budget. The unrestricted full-Pauli readout is not part of this control table.
 
\begin{table*}[!tp]
\caption{Nonlinear classical control. MLP scores are compared with the digital ZZ and feature-matched Pauli runs reported in Table~\ref{tab:matchedcontrols}; \emph{Pauli (matched)} is not the unrestricted full-Pauli implementation. Entries are means $\pm$ sample standard deviations across three seeds. Higher fidelity and lower FID/KID indicate better mean performance; KID is multiplied by $10^3$. Boldface denotes the best mean among these three control models, without implying statistical significance.}
\label{tab:mlpcontrols}
\begingroup\small\setlength{\tabcolsep}{4.5pt}
\begin{ruledtabular}
\begin{tabular}{llccc}
Benchmark & Metric & Classical MLP & Digital QRC (ZZ) & Digital QRC (Pauli, matched) \\
\hline
TFIM ground ($N=2$) & Fidelity & $\mathbf{0.9686}\pm0.0010$ & $0.9653\pm0.0054$ & $0.9674\pm0.0022$ \\
Circular ($N=1$) & Fidelity & $0.7146\pm0.0168$ & $0.7298\pm0.0167$ & $\mathbf{0.7327}\pm0.0311$ \\
Correlated errors ($N=2$) & Fidelity & $0.8103\pm0.0071$ & $0.8064\pm0.0135$ & $\mathbf{0.8339}\pm0.0128$ \\
TFIM thermal ($N=2$) & Fidelity & $0.9323\pm0.0019$ & $\mathbf{0.9490}\pm0.0044$ & $0.9310\pm0.0051$ \\
\hline
Fashion-MNIST & FID & $\mathbf{59.87}\pm2.22$ & $61.16\pm0.76$ & $62.68\pm1.46$ \\
Fashion-MNIST & KID $\times10^3$ & $\mathbf{35.90}\pm2.37$ & $40.43\pm1.06$ & $40.47\pm1.86$ \\
BloodMNIST & FID & $295.02\pm6.70$ & $299.06\pm3.33$ & $\mathbf{279.67}\pm4.26$ \\
BloodMNIST & KID $\times10^3$ & $302.69\pm16.91$ & $337.79\pm6.32$ & $\mathbf{297.56}\pm12.33$ \\
\end{tabular}
\end{ruledtabular}
\endgroup
\end{table*}
 
The MLP gives the highest mean fidelity among these three controls for TFIM ground states ($0.9686$), and ZZ for thermal states ($0.9490$). The feature-matched Pauli readout gives the highest mean for circular states ($0.7327$) and correlated-error states ($0.8339$); for the latter, the MLP and ZZ means are $0.8103$ and $0.8064$, respectively. Thus, the larger correlated-error mean persists in the presence of a trainable nonlinear classical reference, while the TFIM controls show that quantum features do not consistently improve on that reference.
 
For Fashion-MNIST, the MLP has the lowest mean FID ($59.87$) and KID ($35.90\times10^{-3}$), compared with $62.68$ and $40.47\times10^{-3}$ for feature-matched Pauli. For BloodMNIST, feature-matched Pauli gives the lowest mean FID ($279.67$) and KID ($297.56\times10^{-3}$), compared with $295.02$ and $302.69\times10^{-3}$ for the MLP. The BloodMNIST KID difference is small relative to the seed variability. Taken together, the controls show that the observed benefit of the digital feature representation depends on both the target distribution and the classical reference.
 
\section{Discussion}
\label{sec:discussion}

We interpret the reconstruction and generation results in terms of the target data, measured observables, and classical baselines. We then discuss what the analog hardware experiments establish and the limitations of the present benchmarks.

The present architecture connects fixed quantum feature extraction with the repeated predictions required by a diffusion denoiser. Encoding both the noisy representation and diffusion time allows the reservoir features to enter a classical estimate of the clean representation at each evaluated corruption level. The D-Wave implementation realizes this construction through programmable local Ising fields, fixed couplings, and measured spin expectations and correlations. Relative to annealer-based feature extraction for classification~\cite{sakurai2026annealer} and established quantum-reservoir approaches~\cite{fujii2017reservoir,innocenti2023potential}, the contribution is an implementation within time-conditioned reconstruction and latent generative sampling. The quantum-state and image experiments test complementary uses of that architecture: direct recovery of a state representation and repeated denoising along a sampling trajectory.

The reconstruction results show that the contribution of the feature map depends on the target ensemble. For two-qubit TFIM ground states, ridge already attains high fidelity, and the additional mean gains are limited. Circular states expose angular variations that are obscured by global averages, including regions where the QPU helps without improving its mean over the full circle. Correlated coherent errors produce a larger mean gain for the unrestricted digital Pauli readout, while the thermal benchmark extends recovery to mixed targets without imposing a purity constraint. The three-qubit TFIM extension likewise shows variation with the magnetic regime. Resolving fidelity by physical parameters and corruption therefore adds information beyond the aggregate scores.

The two control comparisons clarify the interpretation of the digital results. In the main five-model benchmarks, unrestricted full Pauli gives the highest mean fidelities and lowest mean image distances, but its feature dimension also exceeds that of ZZ. The equal-count control changes observable composition while retaining one observable per qubit and per pair. Its higher correlated-error mean and lower BloodMNIST distances show that a larger output dimension is not necessary for an improvement over ZZ in those tasks. The effect reverses for thermal TFIM states and Fashion-MNIST. Moreover, all digital expectations are evaluated directly in simulation, and equal observable counts do not equalize hardware measurement settings or shots.

The nonlinear classical control gives a complementary view of these task-dependent differences (Sec.~\ref{sec:nonlinearresults}). The MLP has the best mean scores in the TFIM ground-state and Fashion-MNIST control comparisons, while feature-matched Pauli has the best means for circular and correlated-error states and BloodMNIST. The BloodMNIST KID separation from MLP is small relative to seed variability. These results place the reservoir contribution in the context of classical nonlinear processing and support a comparison by task and observable set.

The annealing experiments establish that hardware-derived features can participate in reconstruction and iterative latent generation. Their image-quality results also delimit this demonstration: neither annealing readout improves the ridge mean on either image dataset.

\textit{Scope and limitations.} All comparisons rest on three independent data seeds; the paired tests in Appendix~\ref{app:statistics} are exploratory, none passes the exact sign-flip test, and the reported rankings are therefore observed mean differences rather than established superiority. The MLP control does not match model capacity, training effort, or computational budget, so it bounds rather than settles the comparison with nonlinear classical denoising. The physical scope of the reconstruction task is also limited. Inputs are classically represented, corrupted Pauli vectors, and the target quantum state is not transferred to the annealer. A single denoising evaluation followed by projection onto physical density operators recovers the state estimate. The image application instead samples classical latent vectors through repeated denoising and decodes them to images. Experimental tomography from finite-shot observations and iterative generation of quantum states require separate evaluation. The full Pauli representation uses $4^N-1$ coordinates for $N$ qubits, while hardware execution introduces embedding, annealing, sampling, and readout costs. Avoiding quantum-parameter training does not remove those costs or establish computational or quantum advantage.

Together, the architecture and controls identify observable composition, classical nonlinear prediction, and the target distribution as relevant parts of reservoir-assisted denoising. Reproducibility of the controls also depends on the fixed per-draw observable assignments and complete classical training settings (Sec.~\ref{sec:additionalprotocol} and Appendix~\ref{app:mlp}). Further evaluations can test the observed patterns at fixed measurement budgets, reconstruct from finite-shot data, and account for the full cost of repeated reservoir calls. The present framework provides a common setting for those comparisons across simulated and hardware feature maps.
 
\section{Conclusion}
\label{sec:conclusion}

We introduced a time-conditioned denoiser that combines features from fixed quantum reservoirs with a trained classical ridge readout and implemented its annealing realization on a D-Wave processor. The architecture supports one-step reconstruction of pure and mixed quantum-state representations and repeated denoising in latent-space image generation. In both applications, the noisy input and diffusion time determine the quantum feature map, while task-dependent optimization is confined to the classical readout.

The performance comparisons identify a dependence on the measured representation and target family. Unrestricted digital full Pauli gives the highest mean reconstruction fidelities and lowest mean image distances among the original five implementations. In the separate equal-count comparison, restricted Pauli observables improve the correlated-error and BloodMNIST means relative to ZZ, with no uniform benefit across tasks. The nonlinear classical control further bounds the interpretation: the MLP gives the best means in the TFIM ground-state and Fashion-MNIST controls, while restricted Pauli gives the best means in the circular, correlated-error, and BloodMNIST controls. These three-seed results show why observable composition, feature dimension, and the classical reference must be distinguished when assessing a reservoir contribution.

The D-Wave experiments establish the feasibility of incorporating annealing-derived features into reconstruction and iterative generation under the tested conditions. In state reconstruction, the QPU features raise the mean fidelity over ridge in three of the four families; in image generation, they do not improve on ridge, and neither application demonstrates a computational or quantum advantage. The resulting architecture and control comparisons provide a basis for testing reservoir-assisted denoising with finite-shot inputs, fixed measurement budgets, and complete execution-cost accounting.

\begin{acknowledgments}
This study was funded by the São Paulo Research Foundation (FAPESP) through Project Nos.\ 2025/19585-6 (G.S.F.), 2024/14934-0 (F.M.), 2026/00378-3 (R.S.C.), 2024/00998-6 (F.F.F.; CRISQuaM -- FAPESP Research, Innovation and Dissemination Center, RIDC/CEPID), 2025/15490-0 (F.F.F. and P.M.P.; QuantaNet -- FAPESP Thematic Project Grant), and by the Coordena\c{c}\~ao de Aperfei\c{c}oamento de Pessoal de N\'ivel Superior (CAPES) through Process No.\ 88887.192403/2025-00 (R.D.S.). P.M.P. also acknowledges support from CENPES/Petrobras (Grant No.\ 2025/00615-2) and F.F.F. also acknowledges partial financial support from the Conselho Nacional de Desenvolvimento Científico e Tecnológico (CNPq) through the National Institute of Science and Technology for Applied Quantum Computing, Grant No.~408884/2024-0. The authors acknowledge the use of OpenAI's ChatGPT as an auxiliary tool for mathematical discussions, numerical code development, and manuscript preparation.

\end{acknowledgments}
 
\section*{Code availability}
The code for this work will be made publicly available upon publication.

\section*{Data availability}
The quantum-state datasets generated in this study and the seed-level records underlying the reported tables and figures will be made publicly available upon publication. Fashion-MNIST~\cite{xiao2017fashion} and BloodMNIST~\cite{yang2023medmnist} are publicly available.
 
\onecolumngrid
\appendix
\begin{samepage}
\section{Three-qubit TFIM reconstruction}
\label{app:tfimn3}

The $N=3$ benchmark compares classical ridge, SQA, and the D-Wave QPU separately in the ferromagnetic and paramagnetic regimes. Table~\ref{tab:tfim_n3_results} reports the mean and sample standard deviation over the three data seeds. This extension uses the same fidelity definition as the main reconstruction benchmark.

\begin{appendixtable}
\caption{TFIM reconstruction fidelity for $N=3$ and $T=50$, reported as mean $\pm$ sample standard deviation across data seeds 0, 1, and 2. Statistics are calculated separately for each sampled finite-system regime. Boldface marks the largest mean in each model column.}
\label{tab:tfim_n3_results}
\begin{ruledtabular}
\begin{tabular}{lccc}
Regime & Classical ridge & SQA & D-Wave QPU\\
\hline
Ferromagnetic & $0.94157 \pm 0.01488$ & $0.93980 \pm 0.00897$ & $0.94670 \pm 0.00746$ \\
Paramagnetic & $\mathbf{0.98360} \pm 0.00517$ & $\mathbf{0.99763} \pm 0.00006$ & $\mathbf{0.99793} \pm 0.00006$ \\
\end{tabular}
\end{ruledtabular}
\end{appendixtable}
\end{samepage}

\section{Exploratory statistical comparisons}
\label{app:statistics}

We report exploratory paired comparisons with classical ridge for pure- and mixed-state reconstruction and for both image-generation benchmarks. The tables summarize the paired gains, confidence intervals, and results of the parametric and exact tests.

The models are compared with classical ridge through exploratory, two-sided paired $t$ tests on data-seed-level scores, with nominal 95\% confidence intervals for the mean paired gain. For mixed states, each seed contributes an equally weighted mean across six corruption levels. For BloodMNIST digital models, five circuit realizations are averaged within each seed. Parameter bins, generated images, and circuit realizations are not independent data seeds. All tests use three paired seeds and two degrees of freedom.
 
For quantum states, gain is $100(F_{\mathrm{model}}-F_{\mathrm{ridge}})$ in percentage points; for image metrics, gain is $\mathrm{FID}_{\mathrm{ridge}}-\mathrm{FID}_{\mathrm{model}}$ or $10^3(\mathrm{KID}_{\mathrm{ridge}}-\mathrm{KID}_{\mathrm{model}})$. Thus, a positive gain is favorable in every table. The intervals are pointwise, not simultaneous. Holm's method~\cite{holm1979} adjusts within each family: four comparisons per pure-state family, four for mixed states, eight across FID and KID for BloodMNIST, and seven for Fashion-MNIST.
 
These are post hoc, exploratory comparisons. The paired $t$ tests assume approximately normal differences across independent seed repetitions, an assumption difficult to evaluate with small samples. The exact paired sign-flip $p$ values are shown separately. For three pairs, the smallest attainable two-sided exact $p$ value is $0.25$; hence none of the tabulated exact tests rejects at the 5\% level. Exact sign flipping additionally requires sign-exchangeability under the null. Failure to reject does not establish equivalence, and parametric significance should not be taken as robust significance when the exact tests disagree. For Fashion-MNIST, the comparisons use three paired data seeds; the small number of repetitions limits the resolution of exact significance tests.
 
\subsection{Mixed states and BloodMNIST}
Tables~\ref{tab:statsmixed} and~\ref{tab:statsblood} report paired comparisons against ridge. Mixed-state scores use the equal-corruption seed means summarized in Table~\ref{tab:state_results}. BloodMNIST scores use three matched seeds per model. The independent unit for these tests is the data seed.
 
\begin{appendixtable}
\caption{Mixed-state comparisons against ridge, using three paired seeds and equal weighting over corruption levels. Holm adjusts the four comparisons. Gains and intervals are in fidelity percentage points.}
\label{tab:statsmixed}
\begin{ruledtabular}\begin{tabular}{llrrrrr}
Model & Metric & Mean gain & 95\% CI & $p$ & $p_{\rm Holm}$ & $p_{\rm exact}$\\
\hline
QRC full Pauli & Fidelity (pp) & $+2.983$ & $[1.817, 4.149]$ & $0.0081$ & $0.0326$ & $0.25$\\
D-Wave QPU & Fidelity (pp) & $+1.817$ & $[0.481, 3.152]$ & $0.0280$ & $0.0560$ & $0.25$\\
SQA & Fidelity (pp) & $+1.633$ & $[0.887, 2.379]$ & $0.0111$ & $0.0332$ & $0.25$\\
QRC ZZ & Fidelity (pp) & $+2.517$ & $[0.258, 4.775]$ & $0.0408$ & $0.0560$ & $0.25$\\
\end{tabular}\end{ruledtabular}\end{appendixtable}
\begin{appendixtable}
\caption{BloodMNIST comparisons against ridge, using three paired seeds for every model. Holm adjusts all eight tests across four models and two metrics. Positive gain denotes a reduction in the metric relative to ridge.}
\label{tab:statsblood}
\begin{ruledtabular}\begin{tabular}{llrrrrr}
Model & Metric & Mean gain & 95\% CI & $p$ & $p_{\rm Holm}$ & $p_{\rm exact}$\\
\hline
QRC full Pauli & FID & $+11.412$ & $[0.880, 21.945]$ & $0.0431$ & $0.1343$ & $0.25$\\
D-Wave QPU & FID & $-22.617$ & $[-29.626, -15.607]$ & $0.0051$ & $0.0360$ & $0.25$\\
SQA & FID & $-7.880$ & $[-14.254, -1.506]$ & $0.0336$ & $0.1343$ & $0.25$\\
QRC ZZ & FID & $+5.753$ & $[0.267, 11.238]$ & $0.0458$ & $0.1343$ & $0.25$\\
QRC full Pauli & KID $\times10^3$ & $+56.613$ & $[29.111, 84.116]$ & $0.0125$ & $0.0625$ & $0.25$\\
D-Wave QPU & KID $\times10^3$ & $-47.327$ & $[-55.445, -39.210]$ & $0.0016$ & $0.0127$ & $0.25$\\
SQA & KID $\times10^3$ & $-7.327$ & $[-24.406, 9.751]$ & $0.2062$ & $0.2062$ & $0.25$\\
QRC ZZ & KID $\times10^3$ & $+23.550$ & $[14.049, 33.050]$ & $0.0087$ & $0.0521$ & $0.25$\\
\end{tabular}\end{ruledtabular}\end{appendixtable}

\subsection{Pure-state reconstruction}
Table~\ref{tab:statspure} reports the paired comparisons for the three pure-state families. The mean gains agree, to rounding, with the differences of the global fidelity means in Table~\ref{tab:state_results}.
 
\begin{appendixtable}
\caption{Pure-state paired comparisons against ridge. Fidelity gains and pointwise confidence intervals are in percentage points. Holm adjustment is applied separately within each four-model family; $p_{t}$ is the two-sided paired $t$ test and $p_{\rm exact}$ the two-sided sign-flip test.}
\label{tab:statspure}
\begingroup\small\setlength{\tabcolsep}{6pt}
\begin{ruledtabular}\begin{tabular}{llrlrrr}
Family & Model & Gain (pp) & 95\% CI (pp) & $p_{t}$ & $p_{\rm Holm}$ & $p_{\rm exact}$\\
\hline
TFIM & SQA & $+0.52$ & $[0.32, 0.72]$ & $0.00780$ & $0.02339$ & $0.250$\\
TFIM & QPU & $+0.44$ & $[0.14, 0.74]$ & $0.02391$ & $0.02760$ & $0.250$\\
TFIM & QRC ZZ & $+0.87$ & $[0.70, 1.04]$ & $0.00215$ & $0.00860$ & $0.250$\\
TFIM & QRC full Pauli & $+1.07$ & $[0.52, 1.62]$ & $0.01380$ & $0.02760$ & $0.250$\\
Circular & SQA & $+1.00$ & $[-0.86, 2.86]$ & $0.14720$ & $0.29439$ & $0.250$\\
Circular & QPU & $-0.30$ & $[-1.05, 0.45]$ & $0.22540$ & $0.29439$ & $0.500$\\
Circular & QRC ZZ & $+2.03$ & $[1.68, 2.38]$ & $0.00158$ & $0.00633$ & $0.250$\\
Circular & QRC full Pauli & $+2.93$ & $[2.06, 3.80]$ & $0.00472$ & $0.01417$ & $0.250$\\
Correlated errors & SQA & $+0.42$ & $[-1.49, 2.33]$ & $0.44451$ & $0.44451$ & $0.500$\\
Correlated errors & QPU & $+0.53$ & $[-0.26, 1.32]$ & $0.10307$ & $0.20614$ & $0.250$\\
Correlated errors & QRC ZZ & $+2.04$ & $[0.97, 3.11]$ & $0.01449$ & $0.04347$ & $0.250$\\
Correlated errors & QRC full Pauli & $+4.32$ & $[2.73, 5.91]$ & $0.00724$ & $0.02895$ & $0.250$\\
\end{tabular}\end{ruledtabular}
\endgroup\end{appendixtable}
 
\subsection{Fashion-MNIST generation}
Table~\ref{tab:statsfashion} presents the paired FID and KID comparisons. All metrics use the sign convention that positive gain means a lower (better) image distance relative to ridge.
 
\begin{appendixtable}
\caption{Fashion-MNIST comparisons against ridge. KID gains and intervals are shown in units of $10^3\,\mathrm{KID}$. Holm adjusts the seven FID/KID comparisons jointly.}
\label{tab:statsfashion}
\begingroup\small\setlength{\tabcolsep}{6pt}
\begin{ruledtabular}\begin{tabular}{llrlrrr}
Metric & Model & Gain & 95\% CI & $p_t$ & $p_{\rm Holm}$ & $p_{\rm exact}$\\
\hline
FID & SQA & $-15.39$ & $[-17.38, -13.40]$ & $0.000899$ & $0.002728$ & $0.250$\\
FID & QPU & $-33.29$ & $[-34.78, -31.80]$ & $0.000108$ & $0.000648$ & $0.250$\\
FID & QRC ZZ & $-2.64$ & $[-2.89, -2.39]$ & $0.000478$ & $0.002390$ & $0.250$\\
FID & QRC full Pauli & $+2.21$ & $[1.96, 2.46]$ & $0.000682$ & $0.002728$ & $0.250$\\
KID $\times10^3$ & SQA & $-18.73$ & $[-21.96, -15.50]$ & $0.001602$ & $0.003204$ & $0.250$\\
KID $\times10^3$ & QPU & $-37.05$ & $[-38.04, -36.06]$ & $0.0000389$ & $0.000272$ & $0.250$\\
KID $\times10^3$ & QRC full Pauli & $+1.19$ & $[0.94, 1.44]$ & $0.002346$ & $0.003204$ & $0.250$\\
\end{tabular}\end{ruledtabular}
\endgroup\end{appendixtable}
\section{Nonlinear classical denoiser control}
\label{app:mlp}

We describe the multilayer perceptron used as a nonlinear classical denoiser and the protocol for comparing it with the digital reservoir readouts.

The MLP has two hidden layers with SiLU activations and uses neither dropout nor batch normalization. Both layers have the same width $h\in\{64,256\}$, selected on the validation split together with the weight decay ($10^{-4}$ or $10^{-2}$) by mean-squared error. The hidden-layer parameters learn a nonlinear input--output map. The network receives the same inputs as the ridge baseline, the noisy representation and its time embedding, and is trained with AdamW (learning rate $3\times10^{-3}$, cosine decay) on the full training set for at most 3000 steps, with early stopping on the validation loss checked every 25 steps (patience of 20 checks).

The evaluation covers TFIM ground, circular, correlated-error, and thermal states, followed by Fashion-MNIST and BloodMNIST. Table~\ref{tab:mlpcontrols} reports means and sample standard deviations across three seeds. Its ZZ and matched-Pauli scores use the records in Table~\ref{tab:matchedcontrols}.

\FloatBarrier
\twocolumngrid
\bibliography{references}

@article{chen2024qgdm,
  author = {Chen, Chuangtao and Zhao, Qinglin and Zhou, MengChu and He, Zhimin and Sun, Zhili and Situ, Haozhen},
  title = {Quantum Generative Diffusion Model: A Fully Quantum-Mechanical Model for Generating Quantum State Ensemble},
  year = {2026},
  eprint = {2401.07039},
  archivePrefix = {arXiv},
  primaryClass = {quant-ph},
  journal = {IEEE Transactions on Pattern Analysis and Machine Intelligence},
  doi = {10.1109/TPAMI.2026.3718311},
  note = {Accepted for publication},
  url = {https://arxiv.org/abs/2401.07039v5}
}

@article{zhang2023quddpm,
  author = {Zhang, Bingzhi and Xu, Peng and Chen, Xiaohui and Zhuang, Quntao},
  title = {Generative Quantum Machine Learning via Denoising Diffusion Probabilistic Models},
  journal = {Phys. Rev. Lett.},
  volume = {132},
  pages = {100602},
  year = {2024},
  doi = {10.1103/PhysRevLett.132.100602}
}

@article{mcclean2018barren,
  author  = {McClean, Jarrod R. and Boixo, Sergio and Smelyanskiy, Vadim N. and Babbush, Ryan and Neven, Hartmut},
  title   = {Barren plateaus in quantum neural network training landscapes},
  journal = {Nature Communications},
  volume  = {9},
  pages   = {4812},
  year    = {2018},
  doi     = {10.1038/s41467-018-07090-4}
}

@inproceedings{sohldickstein2015diffusion,
  author = {Sohl-Dickstein, Jascha and Weiss, Eric and Maheswaranathan, Niru and Ganguli, Surya},
  title = {Deep Unsupervised Learning using Nonequilibrium Thermodynamics},
  booktitle = {Proceedings of the 32nd International Conference on Machine Learning},
  series = {Proceedings of Machine Learning Research},
  volume = {37},
  pages = {2256--2265},
  year = {2015},
  publisher = {PMLR},
  url = {https://proceedings.mlr.press/v37/sohl-dickstein15.html}
}

@inproceedings{ho2020ddpm,
  author = {Ho, Jonathan and Jain, Ajay and Abbeel, Pieter},
  title = {Denoising Diffusion Probabilistic Models},
  booktitle = {Advances in Neural Information Processing Systems},
  volume = {33},
  year = {2020},
  url = {https://proceedings.neurips.cc/paper/2020/hash/4c5bcfec8584af0d967f1ab10179ca4b-Abstract.html}
}

@inproceedings{song2021sde,
  author = {Song, Yang and Sohl-Dickstein, Jascha and Kingma, Diederik P. and Kumar, Abhishek and Ermon, Stefano and Poole, Ben},
  title = {Score-Based Generative Modeling through Stochastic Differential Equations},
  booktitle = {International Conference on Learning Representations},
  year = {2021},
  eprint = {2011.13456},
  archivePrefix = {arXiv},
  url = {https://arxiv.org/abs/2011.13456}
}

@inproceedings{song2021ddim,
  author = {Song, Jiaming and Meng, Chenlin and Ermon, Stefano},
  title = {Denoising Diffusion Implicit Models},
  booktitle = {International Conference on Learning Representations},
  year = {2021},
  eprint = {2010.02502},
  archivePrefix = {arXiv},
  url = {https://arxiv.org/abs/2010.02502}
}

@inproceedings{rombach2022latent,
  author = {Rombach, Robin and Blattmann, Andreas and Lorenz, Dominik and Esser, Patrick and Ommer, Bj{\"o}rn},
  title = {High-Resolution Image Synthesis With Latent Diffusion Models},
  booktitle = {Proceedings of the IEEE/CVF Conference on Computer Vision and Pattern Recognition},
  pages = {10684--10695},
  year = {2022},
  url = {https://openaccess.thecvf.com/content/CVPR2022/html/Rombach_High-Resolution_Image_Synthesis_With_Latent_Diffusion_Models_CVPR_2022_paper.html}
}

@article{fujii2017reservoir,
  author = {Fujii, Keisuke and Nakajima, Kohei},
  title = {Harnessing Disordered-Ensemble Quantum Dynamics for Machine Learning},
  journal = {Phys. Rev. Applied},
  volume = {8},
  pages = {024030},
  year = {2017},
  doi = {10.1103/PhysRevApplied.8.024030}
}

@article{sakurai2026annealer,
  author = {Sakurai, Akitada and Hayashi, Aoi and Matsumori, Tadayoshi and Kaji, Daisuke and Kadowaki, Tadashi and Nemoto, Kae},
  title = {Beyond optimization: Harnessing quantum annealer dynamics for machine learning},
  journal = {Phys. Rev. Research},
  volume = {8},
  pages = {033161},
  year = {2026},
  doi = {10.1103/dcvc-blqy}
}

@article{defalco2024quantumlatent,
  author = {De Falco, Francesca and Ceschini, Andrea and Sebastianelli, Alessandro and Le Saux, Bertrand and Panella, Massimo},
  title = {Quantum latent diffusion models},
  journal = {Quantum Machine Intelligence},
  volume = {6},
  pages = {85},
  year = {2024},
  doi = {10.1007/s42484-024-00224-6},
  url = {https://link.springer.com/article/10.1007/s42484-024-00224-6}
}

@inproceedings{nichol2021improved,
  author = {Nichol, Alexander Quinn and Dhariwal, Prafulla},
  title = {Improved Denoising Diffusion Probabilistic Models},
  booktitle = {Proceedings of the 38th International Conference on Machine Learning},
  series = {Proceedings of Machine Learning Research},
  volume = {139},
  pages = {8162--8171},
  year = {2021},
  publisher = {PMLR},
  url = {https://proceedings.mlr.press/v139/nichol21a.html}
}

@inproceedings{karras2022design,
  author = {Karras, Tero and Aittala, Miika and Aila, Timo and Laine, Samuli},
  title = {Elucidating the Design Space of Diffusion-Based Generative Models},
  booktitle = {Advances in Neural Information Processing Systems},
  volume = {35},
  year = {2022},
  eprint = {2206.00364},
  archivePrefix = {arXiv},
  url = {https://arxiv.org/abs/2206.00364}
}

@article{innocenti2023potential,
  author = {Innocenti, L. and Lorenzo, S. and Palmisano, I. and Ferraro, A. and Paternostro, M. and Palma, G. M.},
  title = {Potential and limitations of quantum extreme learning machines},
  journal = {Communications Physics},
  volume = {6},
  pages = {118},
  year = {2023},
  doi = {10.1038/s42005-023-01233-w},
  url = {https://www.nature.com/articles/s42005-023-01233-w}
}

@misc{dwave2026annealing,
  author = {{D-Wave Quantum Inc.}},
  title = {Annealing Implementation and Controls},
  howpublished = {{D-Wave Quantum Computing Products} documentation},
  year = {2026},
  url = {https://docs.dwavequantum.com/en/latest/quantum_research/annealing.html},
  note = {Online documentation; accessed 15 October 2026}
}

@misc{dwave2026parameters,
  author = {{D-Wave Quantum Inc.}},
  title = {{QPU} Solver Parameters},
  howpublished = {{D-Wave Quantum Computing Products} documentation},
  year = {2026},
  url = {https://docs.dwavequantum.com/en/latest/quantum_research/solver_parameters.html},
  note = {Online documentation; accessed 15 October 2026}
}

@misc{xiao2017fashion,
  author = {Xiao, Han and Rasul, Kashif and Vollgraf, Roland},
  title = {{Fashion-MNIST}: A Novel Image Dataset for Benchmarking Machine Learning Algorithms},
  year = {2017},
  eprint = {1708.07747},
  archivePrefix = {arXiv},
  primaryClass = {cs.LG},
  url = {https://arxiv.org/abs/1708.07747}
}

@inproceedings{heusel2017fid,
  author = {Heusel, Martin and Ramsauer, Hubert and Unterthiner, Thomas and Nessler, Bernhard and Hochreiter, Sepp},
  title = {{GANs} Trained by a Two Time-Scale Update Rule Converge to a Local {Nash} Equilibrium},
  booktitle = {Advances in Neural Information Processing Systems},
  volume = {30},
  year = {2017},
  eprint = {1706.08500},
  archivePrefix = {arXiv},
  url = {https://arxiv.org/abs/1706.08500}
}

@inproceedings{binkowski2018kid,
  author = {Bi{\'n}kowski, Miko{\l}aj and Sutherland, Danica J. and Arbel, Michael and Gretton, Arthur},
  title = {Demystifying {MMD GANs}},
  booktitle = {International Conference on Learning Representations},
  year = {2018},
  eprint = {1801.01401},
  archivePrefix = {arXiv},
  url = {https://arxiv.org/abs/1801.01401}
}

@book{nielsen2010quantum,
  author = {Nielsen, Michael A. and Chuang, Isaac L.},
  title = {Quantum Computation and Quantum Information},
  edition = {10th Anniversary},
  publisher = {Cambridge University Press},
  address = {Cambridge},
  year = {2010},
  isbn = {9781107002173}
}

@article{zyczkowski2001induced,
  author = {{\.{Z}}yczkowski, Karol and Sommers, Hans-J{\"u}rgen},
  title = {Induced measures in the space of mixed quantum states},
  journal = {Journal of Physics A: Mathematical and General},
  volume = {34},
  pages = {7111--7125},
  year = {2001},
  doi = {10.1088/0305-4470/34/35/335},
  url = {https://arxiv.org/abs/quant-ph/0012101}
}

@article{uhlmann1976transition,
  author = {Uhlmann, Armin},
  title = {The ``transition probability'' in the state space of a $^{*}$-algebra},
  journal = {Reports on Mathematical Physics},
  volume = {9},
  number = {2},
  pages = {273--279},
  year = {1976},
  doi = {10.1016/0034-4877(76)90060-4}
}

@article{pfeuty1970ising,
  author = {Pfeuty, Pierre},
  title = {The one-dimensional {Ising} model with a transverse field},
  journal = {Annals of Physics},
  volume = {57},
  number = {1},
  pages = {79--90},
  year = {1970},
  doi = {10.1016/0003-4916(70)90270-8}
}

@article{yang2023medmnist,
 author={Yang, Jiancheng and Shi, Rui and Wei, Donglai and Liu, Zequan and Zhao, Lin and Ke, Bilian and Pfister, Hanspeter and Ni, Bingbing},
 title={{MedMNIST v2}: A large-scale lightweight benchmark for 2D and 3D biomedical image classification},
 journal={Scientific Data}, volume={10}, pages={41}, year={2023}, doi={10.1038/s41597-022-01721-8}
}

@article{hoerl1970ridge,
  author = {Hoerl, Arthur E. and Kennard, Robert W.},
  title = {Ridge Regression: Biased Estimation for Nonorthogonal Problems},
  journal = {Technometrics},
  volume = {12}, number = {1}, pages = {55--67}, year = {1970},
  doi = {10.1080/00401706.1970.10488634}
}

@article{smolin2012physical,
  author = {Smolin, John A. and Gambetta, Jay M. and Smith, Graeme},
  title = {Efficient Method for Computing the Maximum-Likelihood Quantum State from Measurements with Additive Gaussian Noise},
  journal = {Phys. Rev. Lett.}, volume = {108}, pages = {070502}, year = {2012},
  doi = {10.1103/PhysRevLett.108.070502}
}

@article{acevedo2020blood,
  author = {Acevedo, Andrea and Merino, Anna and Alf{\'e}rez, Santiago and Molina, {\'A}ngel and Bold{\'u}, Laura and Rodellar, Jos{\'e}},
  title = {A dataset of microscopic peripheral blood cell images for development of automatic recognition systems},
  journal = {Data in Brief}, volume = {30}, pages = {105474}, year = {2020},
  doi = {10.1016/j.dib.2020.105474}
}

@article{holm1979,
  author = {Holm, Sture},
  title = {A Simple Sequentially Rejective Multiple Test Procedure},
  journal = {Scandinavian Journal of Statistics}, volume = {6}, number = {2},
  pages = {65--70}, year = {1979},
  url = {https://www.jstor.org/stable/4615733}
}
\end{document}